\documentclass[
floatfix,
raggedbottom, 
twocolumn,
showpacs, 
showkeys, 
preprintnumbers, 
nofootinbib, 
superscriptaddress
]{revtex4-1}
\usepackage[utf8]{inputenc}
\usepackage[sort&compress]{natbib}
\usepackage[normalem]{ulem}
\usepackage{bm}
\usepackage{times}
\usepackage{amssymb,amsbsy,amsmath,amsfonts}
\usepackage{graphicx}
\usepackage{color}
\usepackage{morefloats}
\usepackage{rotating}
\usepackage{srcltx}
\usepackage{slashed}
\usepackage{subfigure}
\usepackage{multirow}
\usepackage{verbatim}
\usepackage[hypertexnames=false]{hyperref}
\usepackage{tabularx}
\usepackage{braket}
\usepackage{lipsum}

\def\d{\mathrm{d}}

\def\l{\langle}

\renewcommand{\arraystretch}{1.2}

\DeclareUnicodeCharacter{3000}{HEREHEREHERE}

\begin{document}

\title{Relativistic Dynamics in Resolving the Neutron-Deuteron Analyzing-Power Puzzle}

\author{Qing-Yu Zhai}
\affiliation{School of Physics, Beihang University, Beijing 102206, China}

\author{Duo-Lun Ge}
\affiliation{School of Physics, Beihang University, Beijing 102206, China}

\author{Jun-Xu Lu}
\email{ljxwohool@buaa.edu.cn}
\affiliation{School of Physics, Beihang University, Beijing 102206, China}

\author{Rui-Rui Xu}
\email{xuruirui@ciae.ac.cn}
\affiliation{China Nuclear Data Center, China Institute of Atomic Energy, Beijing, 102413, China}

\author{Ju-Jun Xie}
\email{xiejujun@impcas.ac.cn}
\affiliation{Southern Center for Nuclear-Science Theory (SCNT), Institute of Modern Physics, Chinese Academy of Sciences, Huizhou 516000, China}%
\affiliation{Heavy Ion Science and Technology Key Laboratory, Institute of Modern Physics, Chinese Academy of Sciences, Lanzhou 730000, China}%
\affiliation{School of Nuclear Sciences and Technology, University of Chinese Academy of Sciences, Beijing 101408, China}

\author{Haozhao Liang}
\email{haozhao.liang@phys.s.u-tokyo.ac.jp}
\affiliation{Department of Physics, Graduate School of Science, The University of Tokyo, Tokyo 113-0033, Japan}
\affiliation{Quark Nuclear Science Institute, The University of Tokyo, Tokyo 113-0033, Japan}
\affiliation{RIKEN Center for Interdisciplinary Theoretical and Mathematical Sciences, Wako 351-0198, Japan}

\author{Li-Sheng Geng}
\email{lisheng.geng@buaa.edu.cn}
\affiliation{Sino-French Carbon Neutrality Research Center, \'{E}cole Centrale de P\'{e}kin/School
of General Engineering, Beihang University, Beijing 100191, China}
\affiliation{School of Physics, Beihang University, Beijing 102206, China}
\affiliation{Peng Huanwu Collaborative Center for Research and Education, Beihang University, Beijing 100191, China}
\affiliation{Beijing Key Laboratory of Advanced Nuclear Materials and Physics, Beihang University, Beijing 102206, China }
\affiliation{Southern Center for Nuclear-Science Theory (SCNT), Institute of Modern Physics, Chinese Academy of Sciences, Huizhou 516000, China}

\begin{abstract}
The neutron analyzing power in low-energy neutron-deuteron scattering remains a long-standing challenge for \textit{ab initio} calculations with high-precision two-nucleon interactions. To address this puzzle, we derive and solve a new relativistic three-body scattering equation that enables the first application of relativistic chiral two-nucleon interactions to the three-nucleon system. The resulting equation retains the Faddeev--AGS structure while consistently incorporating relativistic kinematics and dynamics throughout the scattering kernel. With the interaction constrained exclusively by two-nucleon observables, the predicted $A_y$ maxima at incident energies of 1.2, 2, 3, 5, and 10 MeV approach the data from LO through NLO to N$^2$LO, showing clear order-by-order convergence. At N$^2$LO, the maxima show little cutoff dependence and agree overall with experiment within the estimated uncertainties. The same interaction also yields triton binding energies close to the experimental value. Further analysis reveals that $A_y$ is particularly sensitive to recoil corrections in subleading two-pion exchanges. Truncating the corresponding amplitudes at first order in the inverse nucleon mass substantially reduces the predicted maxima even after refitting the contact couplings. Such relativistic effects, previously identified in other nuclear and hadronic systems, are expected to play an important role in other polarization observables. 

\end{abstract}

\maketitle

\textit{Introduction.} Neutron-deuteron ($nd$) scattering provides a fundamental testing ground for nuclear forces and few-body dynamics. The Faddeev--AGS equations enable an \textit{ab initio} description of this three-nucleon scattering problem~\cite{Faddeev:1960su,Alt:1967fx}. While modern three-body calculations accurately describe many $nd$ scattering observables, those based on realistic nucleon-nucleon ($NN$) interactions typically underestimate the maximum of the neutron analyzing power $A_y(n)$ by up to $30\%$ at incident neutron energies below about $20~\mathrm{MeV}$~\cite{Gloeckle:1995jg,Huber:1998hu,Kievsky:1995uk,Entem:2001tj}. This discrepancy, known as the $A_y$ puzzle, has persisted for more than three decades~\cite{Howell:1987Ay,Witala:1989cqc,Tornow:1991tca}. 
Conventional phenomenological three-nucleon forces produce only modest changes in low-energy $A_y(n)$~\cite{Witala:2000am,Brune:1998ms}. Recent studies have shown that subleading short-range three-nucleon forces can help resolve the $A_y$ puzzle~\cite{Girlanda:2018xrw,Epelbaum:2019zqc}. Remarkably, a subsequent sensitivity analysis showed that the discrepancy in $A_y$ at 10~MeV can be removed by varying a single low-energy constant within its natural range~\cite{Cava:2026usg}. However, it remains puzzling why this low-energy observable is so sensitive to interactions of such higher chiral order. 

Relativistic dynamics play an important role in nuclear spin phenomena, including spin--orbit splittings and pseudospin symmetry~\cite{Liang:2014dma}. In recent years, a relativistic chiral $NN$ interaction has been developed based on relativistic baryon chiral perturbation theory~\cite{Lu:2021gsb}. At N$^2$LO, it describes $NN$ phase shifts with an accuracy comparable to that of its nonrelativistic counterparts at N$^3$LO. Applications within the Dirac-Brueckner-Hartree-Fock approach have also yielded encouraging descriptions of nuclear-matter saturation, finite-nucleus binding energies and charge radii, and hypernuclear properties~\cite{Zou:2023quo,Shen:2025iue,Zeng:2025fqb}. These studies suggest that relativistic dynamics can significantly influence the spin and momentum dependence of nuclear interactions. In the three-nucleon system, earlier relativistic Faddeev calculations using an interaction that reproduces the CD Bonn phase shifts did not resolve the low-energy $A_y$ puzzle~\cite{Witala:2008va}. The sensitivity of low-energy $A_y$ to relativistic effects, together with its well-established dependence on the $NN$ triplet $P$ waves, motivates a reexamination of this puzzle using relativistic chiral $NN$ interactions. 

In this Letter, we extend relativistic chiral $NN$ interactions to the three-nucleon system for the first time. To this end, we derive and solve a new relativistic three-body scattering equation consistent with the Kadyshevsky equation for the two-nucleon subsystem. We predict low-energy $nd$ observables using only two-nucleon constraints and investigate the spin-dependent dynamics underlying the $A_y$ puzzle.

\textit{Theoretical Formalism.} We start from the diagrammatic multiple-scattering expansion for identical nucleons with pairwise interactions. The interaction $v$ is constructed from the relativistic chiral $NN$ amplitudes of Ref.~\cite{Lu:2021gsb}, using a symmetric energy prescription and promoting additional contact terms to fit different partial-wave sectors independently, as detailed in the Supplementary Material. The two-nucleon amplitude $t$ satisfies the Kadyshevsky equation,
\begin{align}
    t=v+vG_{\mathrm{Kady}}t,
    \label{eq:Kady-main}
\end{align}
where
\begin{align}
    G_{\mathrm{Kady}}(p,s_2)=\frac{m^2}{E_p^2}\frac{1}{\sqrt{s_2}-2E_p+i\epsilon}.
    \label{eq:Kady-propagator}
\end{align}
Here, $\sqrt{s_2}$ is the two-nucleon invariant mass, $m$ is the nucleon mass, and $E_x=\sqrt{m^2+x^2}$. This three-dimensional reduction retains relativistic energies and the positive-energy Dirac structure of the interaction. Defined through the $NN$ scattering amplitude, the kernel $v$ cannot be used directly as an additive interaction in a boosted mass operator without appropriate matching. We therefore construct the three-body equation by matching the Kadyshevsky propagator to the three-nucleon propagator and consistently transforming the two-nucleon amplitude and deuteron wave function. The deuteron appears as a bound-state pole of $t$, with the corresponding vertex denoted by $|\Gamma\rangle$. Its wave function is defined by $|\psi\rangle=G_{\mathrm{Kady}}|\Gamma\rangle$ at $\sqrt{s_2}=m_d$, where $m_d$ is the deuteron mass. 

We embed the deuteron vertex and wave function in the three-body space. We denote by $p$ the pair-rest-frame momentum and by $q$ the spectator momentum in the three-body center-of-mass frame. At total energy $\sqrt{s}$, the pair invariant mass satisfies $s_2=s+m^2-2\sqrt{s}E_q$; requiring $s_2\geq0$ gives $q\leq(s-m^2)/(2\sqrt{s})$~\cite{Stadler:1997iu}. After positive-energy projection, we adopt a reduction scheme in which the single-nucleon and two-nucleon propagators share the same unitarity cut. Their remaining real kinematic factors can be absorbed into the other quantities in the equation, yielding the common three-nucleon propagator
\begin{align}
    &\widetilde{G}(p,q;\sqrt{s})\notag\\
    =&\frac{2m^3}{E_pE_q\sqrt{4E_p^2+q^2}}\frac{1}{\sqrt{s}-E_q-\sqrt{4E_p^2+q^2}+i\epsilon}.
    \label{eq:three-body-propagator}
\end{align}
To relate the Kadyshevsky propagator $G_{\mathrm{Kady}}$ to the three-nucleon propagator $\widetilde G$, we introduce a positive real factor $F$ defined by
\begin{align}
    G_{\mathrm{Kady}}(p,s_2)=\sqrt{\frac{E_q}{m}}F(p,q)\widetilde{G}(p,q;\sqrt{s})F(p,q)\sqrt{\frac{E_q}{m}}.
    \label{eq:propagator-matching}
\end{align}
At fixed spectator momentum $q$, we suppress the corresponding $\delta$-function and transform the two-nucleon amplitude and deuteron wave function as
\begin{align}
    \widetilde{t}(p',p;\sqrt{s},q)=&\sqrt{\frac{E_{q}}{m}}F(p',q)t(p',p;s_2)F(p,q)\sqrt{\frac{E_q}{m}},\notag\\
    |\widetilde{\psi}\rangle=&\sqrt{\frac{mm_d}{E_qE_d}}F^{-1}(p,q)|\psi\rangle,
    \label{eq:matching-transformations}
\end{align}
where $E_d=\sqrt{m_d^2+q^2}$. These transformations preserve the physical on-shell $NN$ amplitude and consistently transform the deuteron pole residue. The corresponding vertex $|\widetilde{\Gamma}\rangle$ satisfies $|\widetilde{\psi}\rangle=\widetilde{G}|\widetilde{\Gamma}\rangle$ at the embedded deuteron pole. The explicit form of $F$ is given in the Supplementary Material. 

\begin{figure}[t]
    \centering
    \includegraphics[width=\columnwidth]{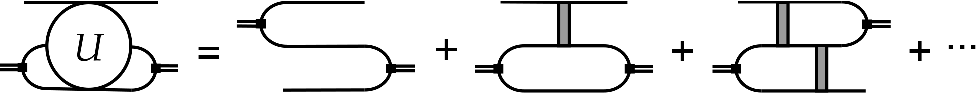}
    \caption{Schematic illustration of elastic neutron--deuteron
    scattering. Single and double lines denote nucleons and deuterons,
    respectively, and shaded blocks represent two-nucleon scattering
    amplitudes.}
    \label{fig:scattering-equation}
\end{figure}

Hereafter, we omit the tildes on $t$, $G$, and $|\psi\rangle$. We choose particle $1$ as the spectator in the reference partition and define $P=P_{12}P_{23}+P_{13}P_{23}$. Permutation symmetry of the propagator implies $[P,G]=0$. The coupled equations then reduce to a single equation for the partition-$1$ breakup component,
\begin{align}
    T|\psi\rangle=tP|\psi\rangle+tGPT|\psi\rangle.
    \label{eq:breakup-equation}
\end{align}
The full breakup amplitude is $(1+P)T|\psi\rangle$. For elastic $nd$ scattering, which is the focus of this work and is illustrated schematically in Fig.~\ref{fig:scattering-equation}, the amplitude reads
\begin{align}
    \langle\psi'|U|\psi\rangle={}&\langle\psi'|PG^{-1}|\psi\rangle+\langle\psi'|PT|\psi\rangle,
    \label{eq:elastic-scattering-equation}
\end{align}
where $|\psi\rangle$ and $|\psi'\rangle$ describe the initial and final deuteron--nucleon configurations in the reference partition, with their respective momenta and spin quantum numbers. The Faddeev--AGS structure is thus recovered from the reduced diagrammatic equations with consistently matched relativistic amplitudes and propagators. The resulting equations satisfy elastic unitarity below the three-nucleon breakup threshold, as explicitly shown in the Supplementary Material. 

\begin{figure*}[t]
    \centering
    \includegraphics[width=14.0cm]{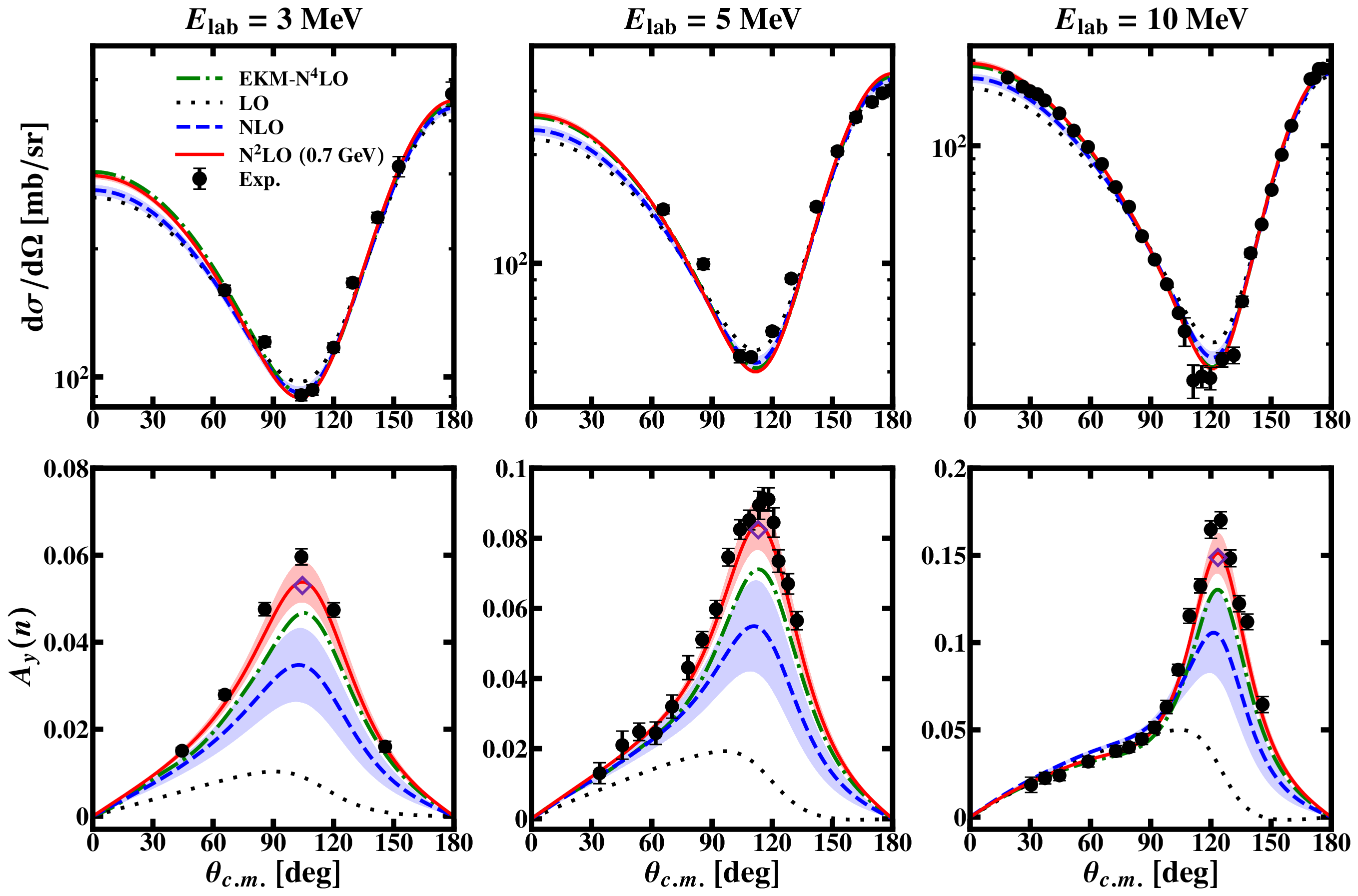}
    \caption{Differential cross sections (upper panels) and neutron analyzing powers $A_y(n)$ (lower panels) for elastic $nd$ scattering at $E_{\mathrm{lab}}=3$, $5$, and $10~\mathrm{MeV}$, from left to right. The relativistic curves are calculated at $\Lambda=0.7~\mathrm{GeV}$, with the EKM-N$^4$LO results~\cite{Epelbaum:2014efa,Epelbaum:2014sza} shown for comparison. The bands represent the estimated chiral truncation uncertainties at NLO and N$^2$LO at the 68\% degree-of-belief (DoB) level. Open purple diamonds mark the N$^2$LO $A_y(n)$ peaks at $\Lambda=0.6~\mathrm{GeV}$. Black circles denote the experimental data taken from EXFOR~\cite{Otuka:2014wzu}, except for the forward-angle cross sections at $10~\mathrm{MeV}$, which are taken from Ref.~\cite{Cava:2026usg}. }
    \label{fig:nd-low-energy}
\end{figure*}

Relativistic effects also enter the scattering kernel through the permutation operator $P$. In the helicity basis, Lorentz boosts between Jacobi partitions act on both the nucleon momenta and spinors, naturally generating the associated Wigner rotations. We retain the corresponding normalization factors and both upper and lower components of the positive-energy Dirac spinors without a momentum expansion. 

We then solve Eq.~\eqref{eq:breakup-equation} using a relativistic extension of the wave-packet continuum discretization method of Ref.~\cite{Zhai:2025grs}, including two-nucleon angular momenta $j\leq3$ and total three-nucleon angular momenta $J\leq17/2$, with both parities treated separately. The elastic spin-scattering matrix $\mathcal{M}$ determines the differential cross section and neutron analyzing power through
\begin{align}
    \frac{\mathrm{d}\sigma}{\mathrm{d}\Omega}&=\frac{1}{6}\mathrm{Tr}(\mathcal{M}\mathcal{M}^\dagger),
    \label{eq:cross-section-main}\\
    A_y(n)&=\frac{\mathrm{Tr}(\mathcal{M}\Sigma_y\mathcal{M}^\dagger)}{\mathrm{Tr}(\mathcal{M}\mathcal{M}^\dagger)},
    \label{eq:power-analysis}
\end{align}
where $\Sigma_y=\mathbb{I}_{3\times3}\otimes\sigma_y$. The diagrammatic derivation, explicit permutation matrix elements, numerical implementation, and observable normalization are provided in the Supplementary Material. 

\begin{figure*}[t]
    \centering
    \includegraphics[width=14.0cm]{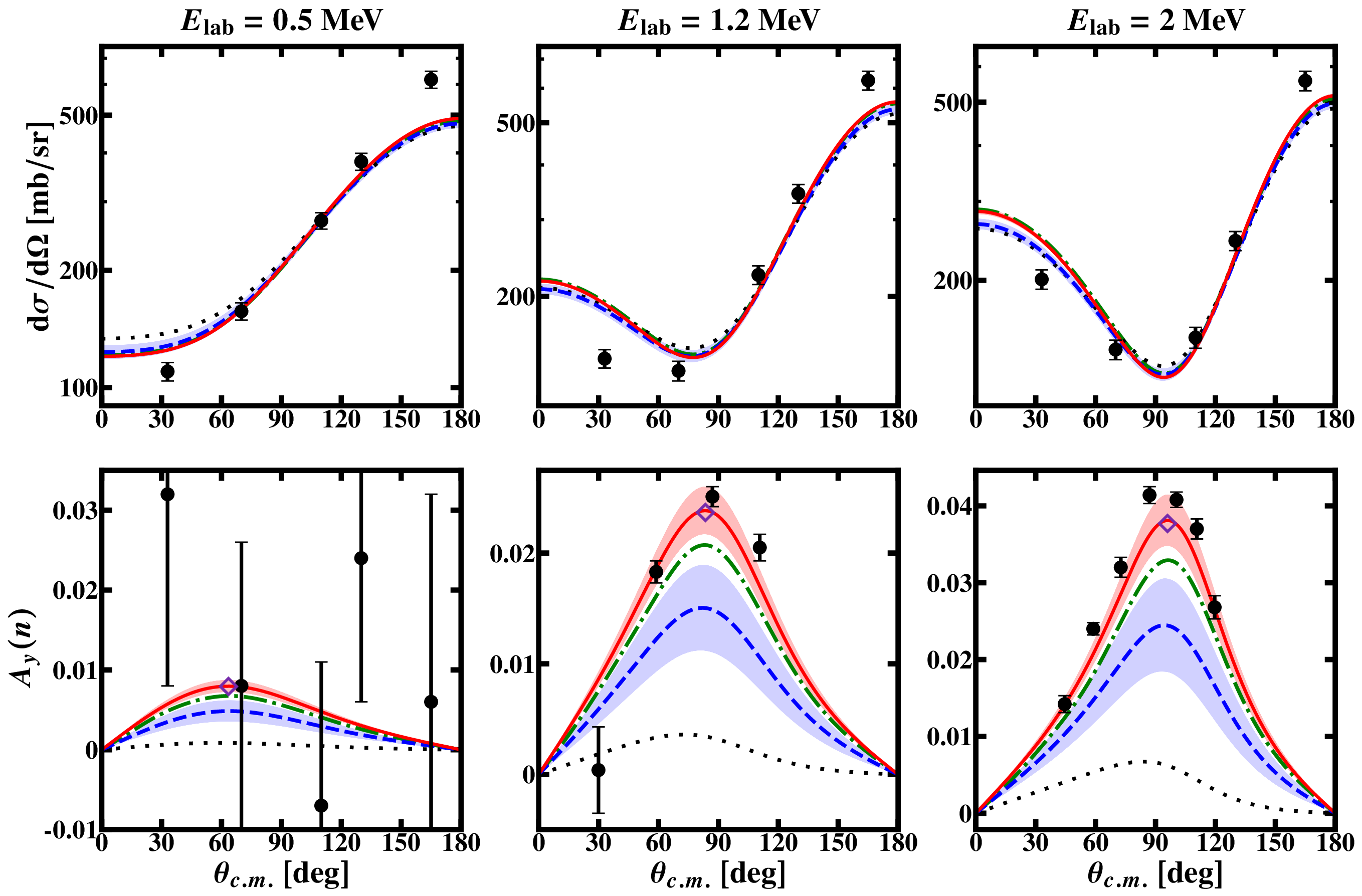}
    \caption{Differential cross sections (upper panels) and neutron
    analyzing powers $A_y(n)$ (lower panels) for elastic $nd$ scattering at $E_{\mathrm{lab}}=0.5$, $1.2$, and
    $2~\mathrm{MeV}$, from left to right. Line styles, uncertainty bands,
    and symbols are the same as in Fig.~\ref{fig:nd-low-energy}.
    Experimental data are taken from Refs.~\cite{PhysRev.128.779,Neidel:2003jbf}.}
    \label{fig:nd-lower-energy}
\end{figure*}

\textit{Numerical Results and Discussion.} Fig.~\ref{fig:nd-low-energy} compares our $NN$-only predictions with elastic $nd$ data at incident neutron energies of 3, 5, and 10~MeV. We estimate the chiral truncation uncertainties from the order-by-order predictions using the Bayesian method with a breakdown scale of 700~MeV~\cite{Furnstahl:2015rha,Melendez:2017phj,Melendez:2019izc,Epelbaum:2019kcf,Maris:2020qne,Epelbaum:2019zqc,Lu:2021gsb}. The calculated $A_y(n)$ peaks approach the data from LO through NLO to N$^2$LO. The N$^2$LO predictions show little cutoff dependence and agree overall with the data within the estimated truncation uncertainties. At 10~MeV, the central value of our $NN$-only prediction is close to the peak obtained with subleading short-range three-nucleon forces in Ref.~\cite{Cava:2026usg}, where the analyzing-power data at this energy were included in the fit. The agreement with experiment persists at lower energies, as shown in Fig.~\ref{fig:nd-lower-energy}. We note in passing that the triton binding energies calculated with the relativistic two-nucleon force, 8.21 and 8.67 MeV for cutoffs of 0.7 and 0.6 GeV, are also in good agreement with the experimental value of 8.48 MeV, compared with the EKM-N$^4$LO result of 7.63 MeV. 

At higher energies of 20, 50, and 65 MeV, our $A_y$ predictions become closer to those of EKM, as shown in Supplementary Fig.~\ref{fig:nd-higher-energy}. This trend is consistent with the decreasing sensitivity of $A_y$ to the $NN$ triplet $P$ waves at higher energies~\cite{Huber:1998hu,Witala:2008va,Tornow:1998qcd}. The phase-shift combination $\Delta_{LS}$ provides a measure of the $NN$ spin-orbit strength in these waves~\cite{Entem:2001tj}. Interestingly, our N$^2$LO interaction and EKM yield similar low-energy values of $\Delta_{LS}$, as shown in Supplementary Table~\ref{tab:np-ls-splitting}, yet Fig.~\ref{fig:nd-low-energy} shows clearly higher $A_y$ maxima in our calculation. 

To understand this difference, we examine the interference between the $nd$ quartet $S$ and $P$ waves, which contributes significantly to low-energy $A_y$~\cite{Ishikawa:1999rg}. The $nd$ $^4P_J$ amplitudes $\mathcal M_J$ enter this interference term through the combination $-5\mathcal M_{1/2}-4\mathcal M_{3/2}+9\mathcal M_{5/2}$. Since the coefficients sum to zero, the common part of the three amplitudes cancels. In the single-scattering model described in the Supplementary Material, angular-momentum recoupling relates this linear combination of $nd$ quartet-$P$ amplitudes to the following combination of $NN$ triplet-$P$ potentials,
\begin{equation}
    \mathcal V_{LS}\equiv2V_{^3P_0}+3V_{^3P_1}-5V_{^3P_2}.
    \label{eq:triplet-P-spin-orbit}
\end{equation}
This combination isolates the $NN$ spin-orbit component and has the same relative weights as $\Delta_{LS}$, up to an overall sign. In the full three-body calculation, however, successive scatterings sample $NN$ amplitudes over a range of intermediate momenta. The resulting interference can therefore be sensitive to the momentum dependence of the $NN$ spin-orbit interaction even when the low-energy values of $\Delta_{LS}$ are similar. 

The spin-orbit component of two-pion exchange (TPE) vanishes in the static limit and first appears at order $1/m$~\cite{Epelbaum:2014efa,Kaiser:2001pc}. For subleading TPE, the $c_i/m$ corrections are known to be sizeable and are included in the EKM interaction already at N$^3$LO, one order earlier than their nominal N$^4$LO assignment~\cite{Epelbaum:2014efa}. This motivates us to examine the sensitivity of $A_y$ to higher-order recoil corrections in subleading TPE. We therefore truncate the corresponding two-pion-cut amplitudes at order $1/m$ while retaining the full leading TPE contribution. We then refit only the contact couplings, keeping the $c_i$, the cutoff $\Lambda=0.7$~GeV, and the relativistic three-body equation fixed. The resulting interaction, denoted by N$^2$LO-refit, maintains the overall quality of the $np$ fit and reduces the residuals in all three $^3P_j$ waves, as shown in Supplementary Table~\ref{tab:phase-shift-residuals}. Despite this improved fit to the triplet $P$ waves, the predicted $A_y$ maxima decrease by about $22\%$ at all three energies, as shown in Table~\ref{tab:ci-peaks}. 

\begin{table}[tb]
    \centering
    \caption{Neutron analyzing-power maxima in elastic $nd$ scattering at three incident neutron energies. N$^2$LO-refit denotes the interaction obtained by truncating the subleading TPE amplitudes at order $1/m$ and refitting only the contact couplings. Both relativistic interactions use $\Lambda=0.7$ GeV. }
    \label{tab:ci-peaks}
    \renewcommand{\arraystretch}{1.15}
    \begin{tabular*}{\columnwidth}{@{}c@{\extracolsep{\fill}}ccc@{}}
    \hline\hline
    Interaction & 3 MeV & 5 MeV & 10 MeV \\
    \hline
    N$^2$LO & 0.0538 & 0.0834 & 0.150 \\
    N$^2$LO-refit & 0.0415 & 0.0649 & 0.118 \\
    EKM-N$^4$LO & 0.0467 & 0.0708 & 0.130 \\
    \hline\hline
    \end{tabular*}
\end{table}

To explore the origin of this reduction, we expand the subleading TPE contribution to $\mathcal V_{LS}$ in inverse powers of the nucleon mass. We denote the two-pion-cut contribution at order $1/m^n$ by $\mathcal V_{LS}^{(n)}$. The nonanalytic momentum dependence that cannot be absorbed into contact terms is contained in the scalar Passarino--Veltman integrals $B_0(t,m_\pi^2,m_\pi^2)$ and $C_0(t,s_2/4-p^2,s_2/4-p'^2;m_\pi^2,m_\pi^2,m^2)$, where $m_\pi$ is the pion mass and $t$ is the Mandelstam variable. With $k=|\bm p'-\bm p|$ and $w=\sqrt{4m_\pi^2+k^2}$, their leading expressions in the $1/m$ expansion are
\begin{align}
    B_0&=R-2L(k), & L(k)&=\frac{w}{k}\ln\frac{w+k}{2m_\pi},\notag\\
    C_0&=-\frac{2\pi}{m}A(k)+\mathcal O(m^{-2}), &
    A(k)&=\frac{1}{2k}\arctan\frac{k}{2m_\pi},
    \label{eq:ci-loop-expansion}
\end{align}
where $R$ is a subtraction constant. The coefficients of $B_0$ and $C_0$ depend on $c_1,\ldots,c_4$. The resulting $1/m$ and $1/m^2$ spin-orbit terms are given explicitly in Supplementary Eqs.~\eqref{eq:ci-so-1m} and~\eqref{eq:ci-so-2m}. The former agrees with the result of Ref.~\cite{Kaiser:2001pc}. In the EKM power counting~\cite{Epelbaum:2014efa}, these terms nominally enter at N$^4$LO and N$^6$LO, respectively. 
%At momenta of order $m_\pi$, this two-order separation corresponds to a nominal suppression factor of $(m_\pi/\Lambda_b)^2\simeq5\%$ for $\Lambda_b=600$ MeV. 
Despite their separation by two chiral orders, the two contributions exhibit a sizeable cancellation. Even in the low-momentum limit, $\mathcal V_{LS}^{(2)}$ cancels about $35\%$ of $\mathcal V_{LS}^{(1)}$, and their magnitudes become comparable at $p=p'\simeq m_\pi$, as shown in Supplementary Fig.~\ref{fig:ci-LS-projection}. Since intermediate momenta of this scale are sampled even in low-energy $nd$ scattering, this cancellation helps explain the sensitivity of $A_y$ to higher-order recoil corrections in subleading TPE. A similar sensitivity has been observed in the chiral expansion of the neutron electric form factor~\cite{Kubis:2000zd}. 

Table~\ref{tab:ci-peaks} also shows that the N$^2$LO-refit interaction yields lower $A_y$ maxima than EKM at all three energies. Whether higher-order recoil corrections in leading TPE contribute to this difference remains to be investigated. 

\textit{Summary and outlook.} We have extended relativistic chiral $NN$ interactions to the three-nucleon system for the first time by deriving and solving a new relativistic three-body scattering equation. The formulation consistently incorporates relativistic effects in the two-nucleon amplitudes, three-nucleon propagation, and particle permutations. It retains the Faddeev--AGS structure, satisfies elastic unitarity below the breakup threshold, and reproduces the nonrelativistic results in the appropriate limit. With the interaction constrained only by two-nucleon phase shifts and the deuteron binding energy, our N$^2$LO predictions for low-energy $A_y$ agree overall with experiment within the estimated uncertainties. The calculated triton binding energies are also close to the experimental value. Truncating subleading TPE at order $1/m$ substantially reduces the predicted $A_y$ maxima, even after refitting the contact couplings. This sensitivity test illustrates how relativistic dynamics can strongly affect low-energy polarization observables, consistent with earlier findings in hadronic~\cite{Geng:2008mf,Shi:2022dhw} and nuclear~\cite{Ginocchio:1996zp,Shen:2025iue} systems. Our results highlight the importance of treating two- and three-nucleon dynamics consistently within a relativistic framework. 

Higher-order calculations will help reduce the truncation uncertainties and test whether the improvement in $A_y$ from LO through N$^2$LO persists. The good description of both the triton binding energy and low-energy $A_y$ with two-nucleon interactions alone suggests that only modest additional contributions may be needed from three-nucleon forces. This possibility can be tested within the same relativistic framework. 

The present study offers a promising resolution of the long-standing $A_y$ puzzle and motivates further studies of low-energy polarization observables. The relativistic three-body framework can be extended to four- and five-nucleon reactions such as deuteron-deuteron and deuteron-triton fusion. 

\textit{Acknowledgments.}
This work was supported in part by the National Natural Science Foundation of China (Grant Nos.~12435007, U2541242, and W2543006) and the Fundamental and Interdisciplinary Disciplines Breakthrough Plan of the Ministry of Education of China-JYB2025XDXM204. L.S.G. thanks Prof. Ulf. Mei{\ss}ner, Prof. E. Epelbaum, and the many participants of the C3NT Workshop on Frontiers of $ab$ $initio$ Nuclear Theory for useful comments on an earlier version of the manuscript. J.X.L. acknowledges support from the National Natural Science Foundation of China under Grant No.12522505. Q.Y.Z. acknowledges support from the China Scholarship Council. H.Z.L. acknowledges support from the JSPS Grant-in-Aid (Grant Nos.~26K07063 and 26K01431). 
\bibliography{Refs}

\setlength{\dbltextfloatsep}{12pt plus 2pt minus 2pt}
\setlength{\textfloatsep}{12pt plus 2pt minus 2pt}
\onecolumngrid
\clearpage

\setcounter{page}{1}
\setcounter{equation}{0}
\setcounter{figure}{0}
\setcounter{table}{0}

\renewcommand{\theequation}{S\arabic{equation}}
\renewcommand{\thefigure}{S\arabic{figure}}
\renewcommand{\thetable}{S\arabic{table}}
\renewcommand{\thepage}{S\arabic{page}}

\renewcommand{\theHequation}{supp.\arabic{equation}}
\renewcommand{\theHfigure}{supp.\arabic{figure}}
\renewcommand{\theHtable}{supp.\arabic{table}}

\begin{center}
    \large\bfseries Supplementary Material
\end{center}
\vspace{\baselineskip}
\thispagestyle{empty}
\twocolumngrid

\allowdisplaybreaks[2]
In this Supplementary Material, we provide some details on the construction of the relativistic chiral nucleon-nucleon interaction, the derivation of the relativistic scattering equation and its numerical solution, the definition of the $S$-matrix and $A_y$, and an analysis of the spin-orbit dynamics relevant to $A_y$. 

\section*{ $NN$ interaction and fitting procedure }
The relativistic N$^2$LO interaction of Ref.~\cite{Lu:2021gsb} describes $NN$ phase shifts with an accuracy comparable to that of heavy-baryon N$^3$LO interactions. Nevertheless, a closer examination of this force revealed the existence of spurious deeply bound states. For three-body applications, we need a fit that excludes these states and reduces the phase-shift residuals that may potentially affect $nd$ observables. Improving the fit in individual partial waves is difficult because some LECs in the original parametrization enter several waves, so reducing a residual in one can increase it in another. In Ref.~\cite{Lu:2021gsb}, promoting two nominal N$^3$LO contact terms to NLO in the $^3P_2$--$^3F_2$ sector relaxed these correlations and improved the $j=2$ phase-shift fit. We therefore extend this strategy by promoting additional contact terms while retaining the pion-exchange amplitudes. This allows us to refit each partial-wave sector independently and exclude parameter sets that generate spurious deeply bound states. 

For applications to three- and higher-body systems, we follow the nuclear-matter study of Ref.~\cite{Zou:2025dao} and use an energy-independent interaction in the Kadyshevsky equation. We set $\sqrt{s_2}\to E_p+E_{p'}$ only in the interaction kernel and replace the regulator of Ref.~\cite{Lu:2021gsb} with the exponential form
\begin{align}
    f_\Lambda(p',p)
    =\exp\left[-\frac{p'^6+p^6}{\Lambda^6}\right],
\end{align}
with cutoff values $\Lambda=0.6$ and $0.7\ \mathrm{GeV}$. 

The low-energy constants are determined by a simultaneous fit to the PWA93 $np$ and $pp$ phase shifts and mixing angles~\cite{Stoks:1993tb}. We fit 32 contact parameters in the $j\leq2$ channels at N$^2$LO, including 28 for $np$ scattering and four specific to $pp$ scattering. The deuteron binding energy also constrains the coupled $^3S_1$--$^3D_1$ fit~\cite{Epelbaum:2014efa}. Only the $np$ results used in the present work are presented below. At LO, the fit includes all channels with $j\leq1$ at $E_{\mathrm{lab}}=1$, $5$, $10$, $25$, $50$, and $100\ \mathrm{MeV}$. At NLO and N$^{2}$LO, the fit is extended to all $j\leq2$ channels and includes the additional energies $E_{\mathrm{lab}}=150$ and $200\ \mathrm{MeV}$. 

For the naturalness constraint, the contact potentials are expressed in terms of the fitted parameters and expanded about $p=p'=0$ through sixth order, 
\begin{align*}
    V_{\kappa,\mathrm{ct}}(p',p)&=\notag\sum_r c_{\kappa r}\,p'^{a_{\kappa r}}p^{b_{\kappa r}}+\mathcal{O}(Q^8),
\end{align*}
where $a_{\kappa r}+b_{\kappa r}=2n_{\kappa r}\leq6$, $\kappa$ labels the independent partial-wave matrix elements and $r$ labels the distinct momentum structures within each matrix element. Motivated by the naturalness estimates of Ref.~\cite{Epelbaum:2014efa}, we use twice the corresponding estimate as the reference scale in the fit, 
\begin{align*}
    c_{\mathrm{ref}}^{(2n)}=2\ \frac{g_A^2}{4\pi^2f_\pi^2\Lambda^{2n}}.
\end{align*}
Here, $g_A$ and $f_\pi$ denote the nucleon axial coupling and the pion decay constant, respectively, and $\Lambda$ is identified with the regulator cutoff. The phase-shift and naturalness contributions to the fitting function are
\begin{align}
    \widetilde{\chi}_{\mathrm{fit}}^2=\sum_{\nu,i}\left[\delta_{\nu}(E_i)-\delta_{\nu}^{\mathrm{PWA93}}(E_i)\right]^2+\sum_{\kappa,r}\left[\frac{c_{\kappa r}}{c_{\mathrm{ref}}^{(2n_{\kappa r})}}\right]^2.
    \label{eq:fit-chi2}
\end{align}
Here, $\nu$ labels the fitted phase shifts and mixing angles in both the $np$ and $pp$ channels; the second term imposes the naturalness constraint. 

\begin{figure*}[t]
    \centering
    \includegraphics[width=15.0cm]{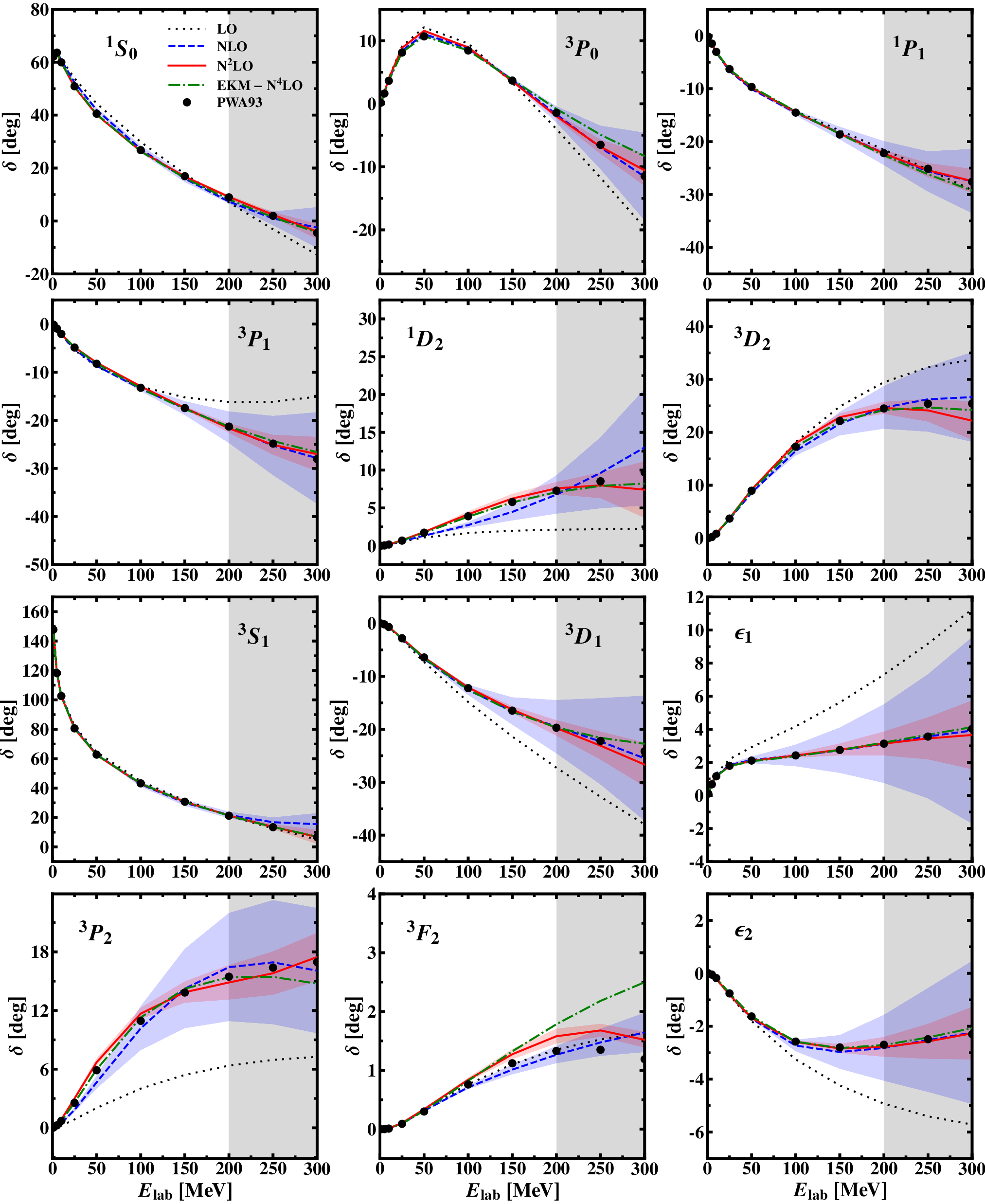}
    \caption{$np$ phase shifts and mixing angles for $j\leq2$, compared with PWA93 (black circles). The relativistic results are shown at $\Lambda=0.7~\mathrm{GeV}$. The NLO and N$^2$LO bands represent the uncertainties at a DoB level of 68\%. The LO fit includes only $j\leq1$ channels up to $100\ \mathrm{MeV}$; the NLO and N$^2$LO fits include $j\leq2$ channels up to $200\ \mathrm{MeV}$. The gray region above $200\ \mathrm{MeV}$ lies outside the fitted energy ranges. }
    \label{fig:NN-phase-shifts-orders}
\end{figure*}

Table~\ref{tab:phase-shift-residuals} and Fig.~\ref{fig:NN-phase-shifts-orders} show the overall improvement of the relativistic fits. The N$^{2}$LO fits reduce the summed squared residuals to $6.445$ and $6.651$ for $\Lambda=0.6$ and $0.7~\mathrm{GeV}$, respectively. The EKM-N\(^{4}\)LO result, $2.903$, is included as a nonrelativistic reference. 

\begin{table*}[t]
    \centering
    \caption{Summed squared $np$ phase-shift and mixing-angle residuals relative to PWA93, in degrees squared, at $E_{\mathrm{lab}}=1$, $5$, $10$, $25$, $50$, $100$, $150$, and $200$ MeV. Total includes $j\leq1$ and the first six energies at LO, and $j\leq2$ and all eight energies otherwise. The last three columns give the $^3D_3$--$^3G_3$ residuals at all eight energies and are excluded from Total. LO, NLO, and N$^2$LO-refit use $\Lambda=0.7$ GeV.}
    \begingroup
    \setlength{\tabcolsep}{2pt}
    \begin{tabular}{@{}c|c*{12}{c}|ccc@{}}
        \hline\hline
        & $\mathrm{Total}$ & $^1S_0$ & $^3P_0$ & $^1P_1$ & $^3P_1$ & $^3S_1$ & $^3D_1$ & $\epsilon_1$ & $^1D_2$ & $^3D_2$ & $^3P_2$ & $^3F_2$ & $\epsilon_2$ & $^3D_3$ & $^3G_3$ & $\epsilon_3$ \\
        \hline
        $\mathrm{LO}$ & 68.4 & 42.3 & 4.48 & 0.243 & 0.763 & 8.94 & 7.70 & 3.92 & - & - & - & - & - & - & - & - \\
        $\mathrm{NLO}$ & 20.3 & 8.83 & 0.450 & 0.367 & 0.441 & 1.39 & 0.235 & 0.005 & 3.53 & 1.09 & 3.82 & 0.019 & 0.078 & - & - & - \\
        $\mathrm{N^2LO}\;(0.6~\mathrm{GeV})$ & 6.45 & 0.56 & 2.05 & 0.078 & 0.278 & 0.313 & 0.400 & 0.007 & 0.411 & 1.17 & 1.08 & 0.069 & 0.023 & 0.127 & 0.011 & 0.010 \\
        $\mathrm{N^2LO}\;(0.7~\mathrm{GeV})$ & 6.65 & 0.618 & 2.04 & 0.082 & 0.283 & 0.301 & 0.055 & 0.001 & 0.380 & 1.00 & 1.78 & 0.094 & 0.015 & 0.071 & 0.002 & 0.079 \\
        $\mathrm{EKM-N^4LO}$ & 2.90 & 1.34 & 0.420 & 0.218 & 0.060 & 0.023 & 0.145 & 0.010 & 0.043 & 0.103 & 0.290 & 0.252 & 0.001 & 0.057 & 0.010 & 0.224 \\
        N$^2$LO-refit & 6.10 & 0.095 & 0.319 & 0.483 & 0.133 & 0.036 & 0.103 & 0.002 & 0.018 & 2.87 & 1.19 & 0.593 & 0.260 & 0.008 & 0.000 & 0.003 \\
        \hline\hline
    \end{tabular}
    \endgroup
    \label{tab:phase-shift-residuals}
\end{table*}

\begin{table}[htb]
    \centering
    \caption{Spin-orbit phase-shift combination
    $\Delta_{LS}=(5\delta_{{}^3P_2}-3\delta_{{}^3P_1}
    -2\delta_{{}^3P_0})/12$ in degrees for $np$ scattering~\cite{Entem:2001tj}.
    Relativistic cutoffs are given in parentheses in GeV.}
    \label{tab:np-ls-splitting}
    \begin{tabular*}{\columnwidth}{@{}c@{\extracolsep{\fill}}cccc@{}}
        \hline\hline
        $T_{\rm lab}$ (MeV) & PWA93 & EKM-N$^4$LO
          & N$^2$LO (0.6) & N$^2$LO (0.7) \\
        \hline
         5 & 0.0675 & 0.0660 & 0.0660 & 0.0697 \\
        10 & 0.203  & 0.197  & 0.199  & 0.209  \\
        25 & 0.932  & 0.921  & 0.943  & 0.979  \\
        50 & 2.73   & 2.76   & 2.79   & 2.86   \\
        \hline\hline
    \end{tabular*}
\end{table}

\begin{figure*}[t]
    \centering
    \includegraphics[width=\textwidth]{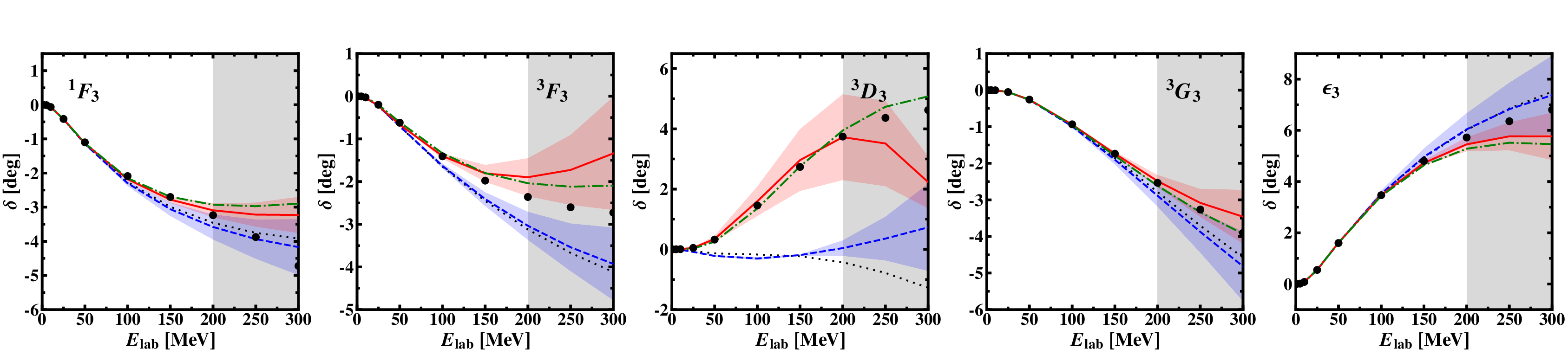}
    \caption{$np$ phase shifts and the mixing angle for $j=3$. The $^3D_3$--$^3G_3$ channel is fitted only at relativistic N$^2$LO. The plotting conventions are the same as in Fig.~\ref{fig:NN-phase-shifts-orders}. }
    \label{fig:NN-phase-shifts-cutoffs}
\end{figure*}

Following the partial-wave truncation of Ref.~\cite{Miller:2022beg}, our three-body calculations retain $NN$ channels with $j\leq3$. We therefore include the two higher-order contact parameters in the $^3D_3$–$^3G_3$ fit to PWA93. The resulting $np$ phase shifts and mixing angle in the $j=3$ channels are shown in Fig.~\ref{fig:NN-phase-shifts-cutoffs}. 

\subsection*{Contact partial-wave expressions}
\begingroup
\setlength{\abovedisplayskip}{6pt plus 2pt minus 1pt}
\setlength{\belowdisplayskip}{6pt plus 2pt minus 1pt}

In uncoupled channels, the coefficients $C_n^{LSJ}$ are fitted directly; within each coupled-channel system, they are expressed in terms of its own fitted parameters $O_i$. The common expressions for the $^3P_0$, $^1P_1$, and $^3P_1$ contact potentials are denoted by $V_\alpha$, and those for $^1D_2$ and $^3D_2$ by $V_\beta$. For the diagonal $^3S_1$--$^3D_1$ components, we use $\xi=3S1,3D1$, with separate coefficients for each component. Only the contact contributions are listed below. At LO, they read:
\begingroup
\allowdisplaybreaks[1]
\begin{align*}
    V^{\text{LO}}_{1S0}&=C_1^{1S0}+C_2^{1S0}\frac{E_{p'}E_p}{m^2},\notag\\
    V^{\text{LO}}_{\alpha}&=C_1^{\alpha}\frac{p'p}{m^2},\notag\\
    V^{\text{LO}}_{\xi}&=C_1^{\xi}+C_2^{\xi}\frac{E_{p'}+E_p}{m}+C_3^{\xi}\frac{E_{p'}E_p}{m^2},\notag\\
    V^{\text{LO}}_{3SD1}&=C_1^{3SD1}+C_2^{3SD1}\frac{E_{p'}+E_p}{m}+C_3^{3SD1}\frac{E_{p'}E_p}{m^2}\notag
\end{align*}
For $^3S_1$--$^3D_1$ at LO, the coefficients are parametrized by $O_1,O_2$:
\begin{alignat*}{2}
    C_1^{3S1}&=O_1+\tfrac{5}{6}O_2,&\quad C_1^{3D1}&=\tfrac{4}{5}O_1+\tfrac{5}{3}O_2,\\
    C_2^{3S1}&=\tfrac{4}{5}O_1+\tfrac{5}{3}O_2,&\quad C_2^{3D1}&=-\tfrac{4}{5}O_1-\tfrac{5}{3}O_2,\\
    C_3^{3S1}&=O_1+\tfrac{10}{3}O_2,&\quad C_3^{3D1}&=\tfrac{4}{5}O_1+\tfrac{5}{3}O_2,\\
    C_1^{3SD1}&=\tfrac{\sqrt{2}}{5}O_1-\tfrac{5}{3\sqrt{2}}O_2,&&\\
    C_2^{3SD1}&=-\tfrac{\sqrt{2}}{5}O_1-\tfrac{5}{6\sqrt{2}}O_2,&&\\
    C_3^{3SD1}&=\tfrac{\sqrt{2}}{5}O_1+\tfrac{5\sqrt{2}}{3}O_2.&&
\end{alignat*}
At NLO, additional contact structures contribute, and the corresponding partial-wave potentials take the form:
\begin{align*}
    V^{\text{NLO}}_{1S0}&=C_1^{1S0}+C_2^{1S0}\frac{E_{p'}E_p}{m^2}+C_3^{1S0}\frac{E_{p'}^2E_p^2}{m^4}\notag\\*
    &+C_4^{1S0}\frac{(E_{p'}-E_p)^2}{m^2}+C_5^{1S0}\frac{(E_{p'}-E_p)^2E_{p'}E_p}{m^4},\notag\\
    V^{\text{NLO}}_{\alpha}&=C_1^{\alpha}\frac{p'p}{m^2}+C_2^{\alpha}\frac{E_{p'}E_pp'p}{m^4}\notag\\*
    &+C_3^{\alpha}\frac{(E_{p'}-E_p)^2p'p}{m^4},\notag\\
    V^{\text{NLO}}_{\beta}&=C^{\beta}-C^{\beta}\frac{E_{p'}^2+E_p^2}{m^2}+C^{\beta}\frac{E_{p'}^2E_p^2}{m^4},\notag\\
    V^{\text{NLO}}_{\xi}&=C_1^{\xi}+C_2^{\xi}\frac{E_{p'}+E_p}{m}+C_3^{\xi}\frac{E_{p'}E_p}{m^2}\notag\\*
    &+C_4^{\xi}\frac{E_{p'}E_p(E_{p'}+E_p)}{m^3}+C_5^{\xi}\frac{E_{p'}^2E_p^2}{m^4}\notag\\*
    &+C_6^{\xi}\frac{(E_{p'}-E_p)^2}{m^2}+C_7^{\xi}\frac{(E_{p'}+E_p)(E_{p'}-E_p)^2}{m^3}\notag\\*
    &+C_8^{\xi}\frac{E_{p'}E_p(E_{p'}-E_p)^2}{m^4},\notag\\
    V^{\text{NLO}}_{3SD1}&=C_1^{3SD1}+C_2^{3SD1}\frac{E_{p'}+E_p}{m}+C_3^{3SD1}\frac{E_{p'}E_p}{m^2}\notag\\*
    &+C_4^{3SD1}\frac{E_{p'}E_p(E_{p'}+E_p)}{m^3}+C_5^{3SD1}\frac{E_{p'}^2E_p^2}{m^4}\notag\\*
    &+C_6^{3SD1}\frac{(E_{p'}-E_p)^2}{m^2}\notag\\*
    &+C_7^{3SD1}\frac{(E_{p'}+E_p)(E_{p'}-E_p)^2}{m^3}\notag\\*
    &+C_8^{3SD1}\frac{E_{p'}E_p(E_{p'}-E_p)^2}{m^4}+C_9^{3SD1}\frac{E_{p}-E_{p'}}{m}\notag\\*
    &+C_{10}^{3SD1}\frac{E_{p'}E_p(E_{p}-E_{p'})}{m^3}+C_{11}^{3SD1}\frac{(E_{p}-E_{p'})^3}{m^3},\notag\\
    V^{\text{NLO}}_{3P2}&=C_1^{3P2}\frac{p'p}{m^2}+C_2^{3P2}\frac{(E_{p'}+E_p)p'p}{m^3}\notag\\*
    &+C_3^{3P2}\frac{E_{p'}E_pp'p}{m^4}+O_{PP}\frac{(E_{p'}+E_p-2m)p'p}{m^3},\notag\\
    V^{\text{NLO}}_{3F2}&=C_1^{3F2}\frac{p'p}{m^2}+C_2^{3F2}\frac{(E_{p'}+E_p)p'p}{m^3}\notag\\*
    &+C_3^{3F2}\frac{E_{p'}E_pp'p}{m^4},\notag\\
    V^{\text{NLO}}_{3PF2}&=C_1^{3PF2}\frac{p'p}{m^2}+C_2^{3PF2}\frac{(E_{p'}+E_p)p'p}{m^3}\notag\\*
    &+C_3^{3PF2}\frac{E_{p'}E_pp'p}{m^4}+C_4^{3PF2}\frac{(E_p-E_{p'})p'p}{m^3}\notag\\*
    &+O_{PF}\frac{p'^3p}{m^3(E_{p'}+m)}.\notag
\end{align*}

\begin{samepage}
Since no additional contact operators enter at N$^{2}$LO, the same contact structures are used in the NLO and N$^{2}$LO fits, with their low-energy constants refitted independently at each order. For the coupled $^3S_1$--$^3D_1$ system at NLO and N$^{2}$LO, the coefficients appearing in its partial-wave components are expressed in terms of eight fitted parameters $O_i$: 
\par
\end{samepage}
\begin{align*}
    C_1^{3S1}&=O_1+\tfrac{5}{6}O_2+\tfrac{1}{6}O_4+3O_5+\tfrac{4\sqrt{2}}{9}O_6,\notag\\
    C_2^{3S1}&=\tfrac{4}{5}O_1+\tfrac{5}{3}O_2-O_4-6O_5+\tfrac{\sqrt{2}}{9}O_6,\notag\\
    C_3^{3S1}&=O_1+\tfrac{10}{3}O_2+O_3-\tfrac{5}{6}O_4-21O_5-\tfrac{7\sqrt{2}}{9}O_6,\notag\\
    C_4^{3S1}&=O_4+6O_5-\tfrac{\sqrt{2}}{9}O_6,\notag\\
    C_5^{3S1}&=-O_3+\tfrac{2}{3}O_4+18O_5+\tfrac{\sqrt{2}}{3}O_6,\notag\\
    C_6^{3S1}&=\tfrac{1}{4}O_3-\tfrac{1}{2}O_4-\tfrac{27}{4}O_5-\tfrac{25}{36\sqrt{2}}O_6\notag\\*
    &-\tfrac{65}{108}O_7+\tfrac{2\sqrt{2}}{3}O_8,\notag\\
    C_7^{3S1}&=\tfrac{1}{3}O_4+3O_5-\tfrac{13}{27}O_7+\tfrac{5}{3\sqrt{2}}O_8,\notag\\
    C_8^{3S1}&=-\tfrac{1}{4}O_3-\tfrac{1}{12}O_4+\tfrac{15}{4}O_5+\tfrac{\sqrt{2}}{24}O_6\notag\\*
    &-\tfrac{65}{108}O_7+\tfrac{17}{6\sqrt{2}}O_8,\notag\\
    C_1^{3D1}&=\tfrac{4}{5}O_1+\tfrac{5}{3}O_2+\tfrac{1}{12}O_4+\tfrac{3}{2}O_5+\tfrac{17}{18\sqrt{2}}O_6,\notag\\
    C_2^{3D1}&=-\tfrac{4}{5}O_1-\tfrac{5}{3}O_2+O_4+6O_5-\tfrac{\sqrt{2}}{9}O_6,\notag\\
    C_3^{3D1}&=\tfrac{4}{5}O_1+\tfrac{5}{3}O_2-\tfrac{13}{6}O_4-15O_5-\tfrac{13}{9\sqrt{2}}O_6,\notag\\
    C_4^{3D1}&=-O_4-6O_5+\tfrac{\sqrt{2}}{9}O_6,\notag\\
    C_5^{3D1}&=\tfrac{25}{12}O_4+\tfrac{27}{2}O_5+\tfrac{\sqrt{2}}{4}O_6,\notag\\
    C_6^{3D1}&=-\tfrac{3}{4}O_4-\tfrac{9}{2}O_5-\tfrac{13}{18\sqrt{2}}O_6-\tfrac{13}{27}O_7+\tfrac{5}{3\sqrt{2}}O_8,\notag\\
    C_7^{3D1}&=-\tfrac{1}{3}O_4-3O_5+\tfrac{13}{27}O_7-\tfrac{5}{3\sqrt{2}}O_8,\notag\\
    C_8^{3D1}&=\tfrac{1}{3}O_4+3O_5-\tfrac{13}{27}O_7+\tfrac{5}{3\sqrt{2}}O_8,\notag\\
    C_1^{3SD1}&=\tfrac{\sqrt{2}}{5}O_1-\tfrac{5}{3\sqrt{2}}O_2+\tfrac{1}{6\sqrt{2}}O_4+\tfrac{3}{\sqrt{2}}O_5-\tfrac{1}{18}O_6,\notag\\
    C_2^{3SD1}&=-\tfrac{\sqrt{2}}{5}O_1-\tfrac{5}{6\sqrt{2}}O_2+\tfrac{1}{2\sqrt{2}}O_4+\tfrac{3}{\sqrt{2}}O_5-\tfrac{1}{18}O_6,\notag\\
    C_3^{3SD1}&=\tfrac{\sqrt{2}}{5}O_1+\tfrac{5\sqrt{2}}{3}O_2+\sqrt{2}O_3+\tfrac{4\sqrt{2}}{3}O_4\notag\\*
    &-6\sqrt{2}O_5-\tfrac{1}{9}O_6,\notag\\
    C_4^{3SD1}&=-\tfrac{1}{2\sqrt{2}}O_4-\tfrac{3}{\sqrt{2}}O_5+\tfrac{1}{18}O_6,\notag\\
    C_5^{3SD1}&=-\sqrt{2}O_3-\tfrac{17}{6\sqrt{2}}O_4+\tfrac{9}{\sqrt{2}}O_5+\tfrac{1}{6}O_6,\notag\\
    C_6^{3SD1}&=\tfrac{1}{2\sqrt{2}}O_3+\tfrac{1}{2\sqrt{2}}O_4-\tfrac{9}{2\sqrt{2}}O_5+\tfrac{1}{36}O_6\notag\\*
    &-\tfrac{13}{54\sqrt{2}}O_7-\tfrac{1}{3}O_8,\notag\\
    C_7^{3SD1}&=-\tfrac{1}{6\sqrt{2}}O_4-\tfrac{3}{2\sqrt{2}}O_5+\tfrac{13}{54\sqrt{2}}O_7-\tfrac{5}{12}O_8,\notag\\
    C_8^{3SD1}&=-\tfrac{1}{2\sqrt{2}}O_3-\tfrac{5}{6\sqrt{2}}O_4+\tfrac{3}{2\sqrt{2}}O_5+\tfrac{1}{12}O_6\notag\\*
    &-\tfrac{13}{54\sqrt{2}}O_7+\tfrac{7}{6}O_8,\notag\\
    C_9^{3SD1}&=-\tfrac{5}{2\sqrt{2}}O_2,\notag\\
    C_{10}^{3SD1}&=\sqrt{2}O_3+2\sqrt{2}O_4-\tfrac{1}{3}O_6,\notag\\
    C_{11}^{3SD1}&=\tfrac{1}{2\sqrt{2}}O_3+\tfrac{1}{\sqrt{2}}O_4-\tfrac{1}{12}O_6-\tfrac{3}{4}O_8.\notag
\end{align*}
% Manuscript convention: O_PP = pi * OO3 and O_PF = pi * OO4 in the fitting code.
\begin{samepage}
The $^3P_2$--$^3F_2$ contact interaction has four fitted parameters: $O_1$, $O_2$, $O_{PP}$, and $O_{PF}$, with the factor $\pi$ absorbed into the latter two. The $C_n$ coefficients depend only on $O_1$ and $O_2$: 
\par
\end{samepage}
\begingroup
\medmuskip=2mu
\thickmuskip=2mu
\jot=4pt
\begin{alignat*}{2}
    C_1^{3P2}&=O_1+\tfrac{26}{15}O_2,&\quad C_1^{3F2}&=\tfrac{12}{13}O_1+\tfrac{13}{5}O_2,\\
    C_2^{3P2}&=\tfrac{12}{13}O_1+\tfrac{13}{5}O_2,&\quad C_2^{3F2}&=-\tfrac{12}{13}O_1-\tfrac{13}{5}O_2,\\
    C_3^{3P2}&=O_1+\tfrac{39}{10}O_2,&\quad C_3^{3F2}&=\tfrac{12}{13}O_1+\tfrac{13}{5}O_2,\\
    C_1^{3PF2}&=\tfrac{\sqrt{6}}{13}O_1-\tfrac{13\sqrt{6}}{15}O_2,&\quad C_3^{3PF2}&=\tfrac{\sqrt{6}}{13}O_1+\tfrac{13\sqrt{6}}{10}O_2,\\
    C_2^{3PF2}&=-\tfrac{\sqrt{6}}{13}O_1-\tfrac{13}{10\sqrt{6}}O_2,&\quad C_4^{3PF2}&=-\tfrac{13}{2\sqrt{6}}O_2.
\end{alignat*}
\endgroup
The reverse mixing components follow from $V_{3DS1}(p',p)=V_{3SD1}(p,p')$ and $V_{3FP2}(p',p)=V_{3PF2}(p,p')$ at the corresponding orders. 
\endgroup

\begin{samepage}
We also give the contact interactions in the $^3D_3$--$^3G_3$ channel. The diagonal terms read:
\par
\end{samepage}
\nopagebreak[4]
\begingroup
\allowdisplaybreaks[1]
\begin{align*}
    V_{\gamma}&={}C_1^{\gamma}+C_2^{\gamma}\frac{E_{p'}+E_p}{m}+C_3^{\gamma}\frac{E_{p'}E_p}{m^2}\\*
    &+C_4^{\gamma}\frac{E_{p'}^3+E_p^3}{m^3}+C_5^{\gamma}\frac{E_{p'}E_p(E_{p'}+E_p)^2}{m^4}\\*
    &+C_6^{\gamma}\frac{E_{p'}^2E_p^2(E_{p'}+E_p)}{m^5}+C_7^{\gamma}\frac{E_{p'}^3E_p^3}{m^6}\\*
    &+C_8^{\gamma}\frac{(E_p-E_{p'})^2}{m^2}+C_9^{\gamma}\frac{(E_p-E_{p'})^2(E_{p'}+E_p)}{m^3}\\*
    &+C_{10}^{\gamma}\frac{E_{p'}E_p(E_p-E_{p'})^2}{m^4}.
\end{align*}
Here $\gamma=3D3,3G3$. The mixing term is:
\begin{align*}
    V_{3DG3}&={}C_1^{3DG3}+C_2^{3DG3}\frac{E_{p'}+E_p}{m}+C_3^{3DG3}\frac{E_{p'}E_p}{m^2}\\*
    &+C_4^{3DG3}\frac{E_{p'}^3+E_p^3}{m^3}+C_5^{3DG3}\frac{E_{p'}E_p(E_{p'}+E_p)^2}{m^4}\\*
    &+C_6^{3DG3}\frac{E_{p'}^2E_p^2(E_{p'}+E_p)}{m^5}+C_7^{3DG3}\frac{E_{p'}^3E_p^3}{m^6}\\*
    &+C_8^{3DG3}\frac{(E_p-E_{p'})^2}{m^2}\\*
    &+C_9^{3DG3}\frac{(E_p-E_{p'})^2(E_{p'}+E_p)}{m^3}\\*
    &+C_{10}^{3DG3}\frac{E_{p'}E_p(E_p-E_{p'})^2}{m^4}+C_{11}^{3DG3}\frac{E_p-E_{p'}}{m}\\*
    &+C_{12}^{3DG3}\frac{E_p^3-E_{p'}^3}{m^3}\\*
    &+C_{13}^{3DG3}\frac{E_{p'}^2E_p^2(E_p-E_{p'})}{m^5}+C_{14}^{3DG3}\frac{(E_p-E_{p'})^3}{m^3}.
\end{align*}
\endgroup
The coefficients depend on two independent parameters, $O_1$ and $O_2$, for this coupled system:
\begingroup
\medmuskip=2mu
\thickmuskip=2mu
\jot=4pt
\allowdisplaybreaks[1]
\begin{alignat*}{2}
    C_1^{3D3}&=O_1+\tfrac{75}{28}O_2, &\quad C_1^{3G3}&=\tfrac{24}{25}O_1+\tfrac{25}{7}O_2,\\
    C_2^{3D3}&=\tfrac{24}{25}O_1+\tfrac{25}{7}O_2, &\quad C_2^{3G3}&=-\tfrac{24}{25}O_1-\tfrac{25}{7}O_2,\\
    C_3^{3D3}&=-O_1-\tfrac{25}{42}O_2, &\quad C_3^{3G3}&=-\tfrac{24}{25}O_1-\tfrac{25}{7}O_2,\\
    C_4^{3D3}&=-\tfrac{48}{25}O_1-\tfrac{50}{7}O_2, &\quad C_4^{3G3}&=\tfrac{48}{25}O_1+\tfrac{50}{7}O_2,\\
    C_5^{3D3}&=-\tfrac{1}{4}O_1-\tfrac{575}{336}O_2, &\quad C_5^{3G3}&=-\tfrac{6}{25}O_1-\tfrac{25}{28}O_2,\\
    C_6^{3D3}&=\tfrac{24}{25}O_1+\tfrac{25}{7}O_2, &\quad C_6^{3G3}&=-\tfrac{24}{25}O_1-\tfrac{25}{7}O_2,\\
    C_7^{3D3}&=O_1+\tfrac{100}{21}O_2, &\quad C_7^{3G3}&=\tfrac{24}{25}O_1+\tfrac{25}{7}O_2,\\
    C_8^{3D3}&=-O_1-\tfrac{75}{28}O_2, &\quad C_8^{3G3}&=-\tfrac{24}{25}O_1-\tfrac{25}{7}O_2,\\
    C_9^{3D3}&=\tfrac{24}{25}O_1+\tfrac{25}{7}O_2, &\quad C_9^{3G3}&=-\tfrac{24}{25}O_1-\tfrac{25}{7}O_2,\\
    C_{10}^{3D3}&=-\tfrac{3}{4}O_1-\tfrac{1025}{336}O_2, &\quad C_{10}^{3G3}&=-\tfrac{18}{25}O_1-\tfrac{75}{28}O_2.
\end{alignat*}
\allowdisplaybreaks[1]
\begin{alignat*}{2}
    C_2^{3DG3}&=-\tfrac{2\sqrt{3}}{25}O_1-\tfrac{25}{28\sqrt{3}}O_2,&\hspace{6pt} C_1^{3DG3}&=\tfrac{2\sqrt{3}}{25}O_1-\tfrac{25\sqrt{3}}{14}O_2,\\
    C_3^{3DG3}&=-\tfrac{2\sqrt{3}}{25}O_1+\tfrac{125}{7\sqrt{3}}O_2,&\hspace{6pt} C_4^{3DG3}&=\tfrac{4\sqrt{3}}{25}O_1+\tfrac{25}{14\sqrt{3}}O_2,\\
    C_5^{3DG3}&=-\tfrac{\sqrt{3}}{50}O_1-\tfrac{275}{56\sqrt{3}}O_2,&\hspace{6pt} C_7^{3DG3}&=\tfrac{2\sqrt{3}}{25}O_1+\tfrac{50}{7\sqrt{3}}O_2,\\
    C_6^{3DG3}&=-\tfrac{2\sqrt{3}}{25}O_1-\tfrac{25}{28\sqrt{3}}O_2,&\hspace{6pt} C_{11}^{3DG3}&=-\tfrac{25}{4\sqrt{3}}O_2,\\
    C_8^{3DG3}&=-\tfrac{2\sqrt{3}}{25}O_1+\tfrac{25\sqrt{3}}{14}O_2,&\hspace{6pt} C_{12}^{3DG3}&=\tfrac{25}{6\sqrt{3}}O_2,\\
    C_9^{3DG3}&=-\tfrac{2\sqrt{3}}{25}O_1-\tfrac{25}{28\sqrt{3}}O_2,&\hspace{6pt} C_{13}^{3DG3}&=-\tfrac{25}{4\sqrt{3}}O_2,\\
    C_{10}^{3DG3}&=-\tfrac{3\sqrt{3}}{50}O_1-\tfrac{125}{56\sqrt{3}}O_2,&\hspace{6pt} C_{14}^{3DG3}&=\tfrac{25}{12\sqrt{3}}O_2.
\end{alignat*}
\endgroup
The reverse mixing component follows from $V_{3GD3}(p',p)=V_{3DG3}(p,p')$.

\endgroup

\section*{Two-body subsystem}

In the Kadyshevsky convention, the partial-wave form of Eq.~\eqref{eq:Kady-main} is
\begin{align}
    t(p',p;s_2)&=v(p',p)+\notag\\
    &\int_0^\infty\frac{k^2\d k}{(2\pi)^3}\,
    v(p',k)G_{\mathrm{Kady}}(k,s_2)t(k,p;s_2),
    \label{eq:Kady}
\end{align}
The propagator $G_{\mathrm{Kady}}$ is given in Eq.~\eqref{eq:Kady-propagator}; coupled-channel sums are implicit. 

The deuteron appears as a bound-state pole of the coupled $^3S_1$--$^3D_1$ $t$ matrix at $\sqrt{s_2}=m_d$. At the pole, the deuteron vertex function satisfies
\begin{align}
    |\Gamma\rangle
    =\left.vG_{\mathrm{Kady}}(s_2)|\Gamma\rangle
    \right|_{\sqrt{s_2}=m_d}.
    \label{eq:deuteron-vertex}
\end{align}
Using the vertex--wave-function relation given in the main text, the deuteron pole normalization becomes~\cite{Adam:1997rb}
\begin{align}
    \left.
    \left\langle\psi\left|
    \frac{\partial}{\partial\sqrt{s_2}}
    \left[G_{\mathrm{Kady}}^{-1}(s_2)-v\right]
    \right|\psi\right\rangle
    \right|_{\sqrt{s_2}=m_d}=1.
    \label{eq:normalization}
\end{align}

\section*{Derivation of the relativistic three-body equation}

We first derive the relativistic three-body scattering equations from the Feynman-diagram expansion for pairwise interactions, without specifying a three-dimensional reduction. In spectator partition $i$, $t_i$ denotes the two-nucleon scattering amplitude, while $|\Gamma_i\rangle$ and $|\psi_i\rangle$ denote the embedded deuteron vertex and the corresponding bound-state wave function.
The vertices are related by particle permutations, with the antisymmetrized combination
\begin{align}
    |\Gamma_{\mathrm{in}}\rangle
    =(1+P)|\Gamma_1\rangle,
\end{align}
Here, $P$ is the permutation operator defined in the main text. The wave functions obey the analogous relation.

\begin{figure}[tb]
    \centering
    \includegraphics[width=5.8cm]{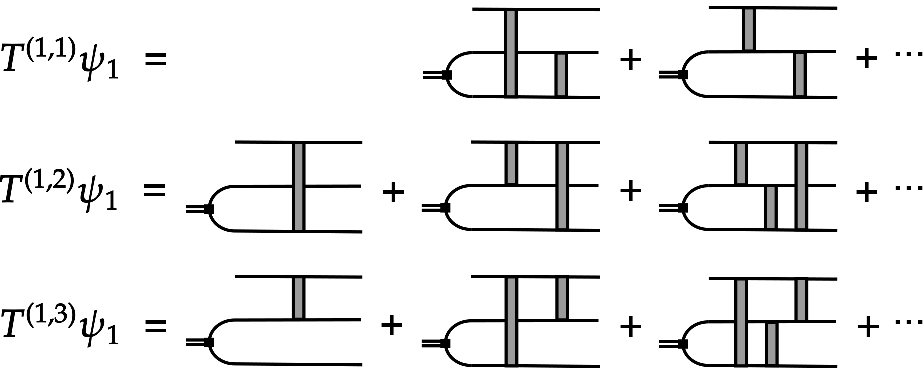}
    \caption{Diagrammatic multiple-scattering series for
    $T^{(1,j)}|\psi_1\rangle$ ($j=1,2,3$).}
    \label{fig:breakup-series}
\end{figure}

Let $T^{(n,i)}|\psi_n\rangle$ denote the contribution with initial spectator $n$ and spectator $i$ after the last interaction. Taking initial partition $1$ as an example, we obtain the connected multiple-scattering series shown in Fig.~\ref{fig:breakup-series}. The series starts with $t_2$ or $t_3$, since interactions within the incident deuteron are already included in its bound-state vertex. 
Summing over the initial spectator partitions, we define $T^{(i)}|\psi_i\rangle\equiv\sum_nT^{(n,i)}|\psi_n\rangle$. The resulting components satisfy
\begin{align}
    \begin{pmatrix}
        T^{(1)}|\psi_1\rangle\\
        T^{(2)}|\psi_2\rangle\\
        T^{(3)}|\psi_3\rangle
    \end{pmatrix}&=
    \begin{pmatrix}
        t_1g_3|\Gamma_2\rangle+t_1g_2|\Gamma_3\rangle\\
        t_2g_1|\Gamma_3\rangle+t_2g_3|\Gamma_1\rangle\\
        t_3g_2|\Gamma_1\rangle+t_3g_1|\Gamma_2\rangle
    \end{pmatrix}\notag\\
    &+
    \begin{pmatrix}
        0 & t_1G_1 & t_1G_1 \\
        t_2G_2 & 0 & t_2G_2 \\
        t_3G_3 & t_3G_3 & 0
    \end{pmatrix}
    \begin{pmatrix}
      T^{(1)}|\psi_1\rangle\\
      T^{(2)}|\psi_2\rangle\\
      T^{(3)}|\psi_3\rangle
    \end{pmatrix},
    \label{eq:coupled-breakup-components}
\end{align}
Here, $g_i$ is the propagator of nucleon $i$, and $G_i$ is the two-nucleon propagator associated with spectator partition $i$. Operator products imply integrations over intermediate four-momenta and sums over internal indices. 

For identical nucleons, the quantities in different spectator partitions are related by
\begin{align}
    t_2&=P_{12}P_{23}t_1(P_{12}P_{23})^{-1},\notag\\
    t_3&=P_{13}P_{23}t_1(P_{13}P_{23})^{-1},\notag\\
    |\psi_2\rangle&=P_{12}P_{23}|\psi_1\rangle,\notag\\
    |\psi_3\rangle&=P_{13}P_{23}|\psi_1\rangle.\notag
    % \label{eq:permutation-relations}
\end{align}
The operators $g_i$ and $G_i$ transform in the same way as $t_i$, while $|\Gamma_i\rangle$ transforms in the same way as $|\psi_i\rangle$. Likewise, $T^{(2)}|\psi_2\rangle=P_{12}P_{23}T^{(1)}|\psi_1\rangle$ and $T^{(3)}|\psi_3\rangle=P_{13}P_{23}T^{(1)}|\psi_1\rangle$. 

\begin{figure}[tb]
    \centering
    \includegraphics[width=6.0cm]{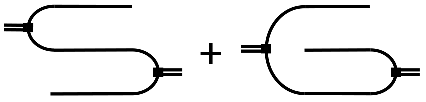}
    \caption{Nucleon-exchange processes contributing to the elastic scattering
    amplitude.}
    \label{fig:elastic-exchange}
\end{figure}

We now adopt the positive-energy projection and three-dimensional reduction specified in the main text, with the common propagator given in Eq.~\eqref{eq:three-body-propagator}. Its prefactor combines the $m/E$ factors associated with the Lorentz-invariant on-shell nucleon measures in the positive-energy reduction with the Jacobian of the transformation to Jacobi momenta. To embed the Kadyshevsky amplitude in the three-body system, we first relate $G_{\mathrm{Kady}}$ to the common propagator $\widetilde G$. The required factor $F$ follows from Eq.~\eqref{eq:propagator-matching} as
\begin{align}
    F(p,q)=\left[\frac{\sqrt{s_2}+2E_p}{\sqrt{s}-E_q+\sqrt{4E_p^2+q^2}}\frac{\sqrt{4E_p^2+q^2}}{2E_p}\right]^{1/2}.
    \label{eq:matching-factor}
\end{align}
The full three-body matrix element of $\widetilde t$ is obtained by multiplying its fixed-$q$ expression in Eq.~\eqref{eq:matching-transformations} by $\delta(q'-q)/(q'q)$. The deuteron wave-function normalization is adjusted consistently with the amplitude and propagator matching. We henceforth omit the tildes and write $T\equiv T^{(1)}$. With the above reduction and matching, the permutation relations and $[P,G]=0$ reduce Eq.~\eqref{eq:coupled-breakup-components} to Eq.~\eqref{eq:breakup-equation} of the main text. Including the nucleon-exchange contributions shown in Fig.~\ref{fig:elastic-exchange} gives the elastic scattering amplitude in Eq.~\eqref{eq:elastic-scattering-equation}. 

\section*{Relativistic permutation operator and numerical implementation}

We solve the relativistic three-body scattering equation using a relativistic extension of the wave-packet continuum discretization (WPCD) method. To construct the scattering kernel in the wave-packet basis, we first evaluate the permutation matrix elements in the momentum-space partial-wave basis of Ref.~\cite{Zhai:2025grs}: 
\begin{widetext}
    \begin{align}
        \l pq\gamma|P_{13}P_{23}|p'q'\gamma'\rangle=&\sum_{hh'}C^{hh'}_{\gamma\gamma'}\int\d\cos\theta\d\cos\theta'\d\chi\ d^J_{m-\lambda_1,m'-\lambda_3'}\left(\chi\right)d^{j'}_{m',\lambda_1'-\lambda_2'}\left(\theta'\right)d^{j}_{m,\lambda_2-\lambda_3}\left(\theta\right)\notag\\*
        &\times e^{i\pi s_1}\l q\lambda_1|\mathcal{U}^{-1}[R(\pi,\pi,0)]\mathcal{U}[R(V)]\mathcal{U}[Z(q')]\mathcal{U}[R(0,\theta',0)]|p'\lambda_1'\rangle\notag\\*
        &\times e^{-i\pi s_2}\l p\lambda_2|\mathcal{U}^{-1}[R(0,\theta,0)]\mathcal{U}^{-1}[Z(q)]\mathcal{U}[R(V)]\mathcal{U}[Z(q')]\mathcal{U}[R(0,\theta',0)]\mathcal{U}[R(\pi,\pi,0)]|p'\lambda_2'\rangle\notag\\*
        &\times \l p\lambda_3|\mathcal{U}^{-1}[R(\pi,\pi,0)]\mathcal{U}^{-1}[R(0,\theta,0)]\mathcal{U}^{-1}[Z(q)]\mathcal{U}[R(V)]\mathcal{U}[R(\pi,\pi,0)]|q'\lambda_3'\rangle. 
        \label{eq:P-matrix-element}
    \end{align}
\end{widetext}
The definitions of $R(V)$, $Z(q)$, and $\mathcal{U}$ follow the conventions of Ref.~\cite{Zhai:2025grs}. Here, $h^{(\prime)}=\{m^{(\prime)},\lambda_1^{(\prime)},\lambda_2^{(\prime)},\lambda_3^{(\prime)}\}$, while $C_{\gamma\gamma'}^{hh'}$ is the corresponding spin-angular and isospin recoupling coefficient:
    \begin{widetext}
\begin{equation}
        \begin{split}
            C^{hh'}_{\gamma\gamma'}&=\frac{1}{2}\frac{(-1)^t}{2J+1}
            \left\{\begin{array}{ccc}
            t_1 & t_2 & t' \\
            t_3 & T & t
            \end{array}\right\}\sqrt{(2l+1)(2l'+1)(2\lambda+1)(2\lambda'+1)(2t+1)(2t'+1)}\\
            &\times \l \lambda0\Sigma m\!-\!\lambda_1|Jm\!-\!\lambda_1\rangle
            \l jms_1\!-\!\lambda_1|\Sigma m\!-\!\lambda_1\rangle\l l0s\lambda_2\!-\!\lambda_3|j\lambda_2\!-\!\lambda_3\rangle
            \l s_2\lambda_2s_3\!-\!\lambda_3|s\lambda_2\!-\!\lambda_3\rangle\\
            &\times \l \lambda'0\Sigma'm'\!-\!\lambda_3'|Jm'\!-\!\lambda_3'\rangle
            \l j'm's_3\!-\!\lambda_3'|\Sigma'm'\!-\!\lambda_3'\rangle\l l'0s'\lambda_1'\!-\!\lambda_2'|j'\lambda_1'\!-\!\lambda_2'\rangle
            \l s_1\lambda_1's_2\!-\!\lambda_2'|s'\lambda_1'\!-\!\lambda_2'\rangle.
            \label{eq:C-factor}
        \end{split}
    \end{equation}
\end{widetext}
For the momentum configuration in Fig.~\ref{configuration}, $\eta$ and $\zeta$ denote the single-particle and subsystem boost rapidities, respectively. Subsystem boosts act on both momenta and spinors, generating the Wigner rotations. We retain the full helicity-spinor structure:
\begin{align}
    |p\lambda\rangle&\equiv\begin{pmatrix}
        \cosh\frac{\eta_p}{2} \\ 2\lambda\sinh\frac{\eta_p}{2}
    \end{pmatrix}\chi_{\lambda},\notag\\
    &
    \text{with}\ \ \chi_{\frac{1}{2}}=\begin{pmatrix}
        1 \\ 0
    \end{pmatrix},\ 
    \chi_{-\frac{1}{2}}=\begin{pmatrix}
        0 \\ 1
    \end{pmatrix},\notag
\end{align}
where $\cosh\eta_p=E_p/m$ and $\sinh\eta_p=p/m$. For a two-particle subsystem recoiling against a spectator of momentum $q$, we define
\begin{align}
    \cosh\zeta_q=\frac{\sqrt{4E_p^2+q^2}}{2E_p},\qquad\sinh\zeta_q=\frac{q}{2E_p},\notag
\end{align}
with the corresponding primed quantities defined analogously. 

The three-body scattering equation is discretized using relativistic energy wave packets. For the pair momentum, these are defined by
\begin{align}
    |p_i\rangle
    =\frac{1}{N_i}\int_{\mathcal D_i}p\,\mathrm dp\,
    \sqrt{\frac{p}{E_p}}\,|p\rangle,
    \label{eq:wave-packet}
\end{align}
where $\mathcal D_i=[p_{i-1},p_i]$ and $N_i=\sqrt{\Delta E_{p_i}}$, with $\Delta E_{p_i}=E_{p_i}-E_{p_{i-1}}$. The spectator-momentum packets are defined analogously. In this basis, Eq.~\eqref{eq:P-matrix-element} becomes
    \begin{widetext}
\begin{align}
        &\l p_mq_i\gamma|P_{13}P_{23}|p_nq_j\gamma'\rangle\notag\\
        =&\frac{1}{\sqrt{\Delta E_{p_m}\Delta E_{p_n}\Delta E_{q_i}\Delta E_{q_j}}}\sum_{hh'}\int \d p\d p'\d q\d q'\int_{-1}^{1}\d\cos\chi\ \left(\frac{E_pE_{p'}}{pp'}\right)^{1/2}\left(\frac{qq'}{E_qE_{q'}}\right)^{3/2}\frac{\sqrt{4E_{p'}^2+q'^2}}{2E_k}\frac{\sqrt{4E_p^2+q^2}}{2E_k}\notag\\
        &\times C_{\gamma\gamma'}^{hh'}(-1)^{s_1-\lambda_1}d^{J}_{m-\lambda_1,m'-\lambda_3'}(\chi)d^{j}_{m,\lambda_2-\lambda_3}(\theta)d^{j'}_{m',\lambda_1'-\lambda_2'}(\theta')d_{\lambda_1\lambda_1'}^{s_1}(\beta_1)d_{\lambda_2\lambda_2'}^{s_2}(\beta_{21}+\beta_{23})d_{\lambda_3\lambda_3'}^{s_3}(-\beta_3)\delta(p-\pi_1)\delta(p'-\pi_3),
        \label{eq:P-matrix-element-final}
    \end{align}
\end{widetext}
Here, $\pi_i=\sqrt{E_{\pi_i}^2-m^2}$ for $i=1,3$, with
\begin{align}
    E_k=&(m^2+q^2+q'^2+2q'q\cos\chi)^{1/2},\label{eq:Ek}\\
    E_{\pi_1}=&\frac{1}{2}\left\{\middle(E_k+E_{q'}\middle)^2-q^2\right\}^{1/2},\label{eq:pi1}\\
    E_{\pi_3}=&\frac{1}{2}\left\{\middle(E_k+E_q\middle)^2-q'^2\right\}^{1/2}.\label{eq:pi3}
\end{align}
The angular variables are determined from the hyperbolic law of cosines in Minkowski space~\cite{Wick:1962zz}:
\begin{align}
    \cos\theta=&\frac{\cosh\eta_p\cosh\zeta_q-\cosh\eta_{q'}}{\sinh\eta_p\sinh\zeta_q},\label{eq:theta}\\
    \cos\theta'=&\frac{\cosh\eta_q-\cosh\eta_{p'}\cosh\zeta_{q'}}{\sinh\eta_{p'}\sinh\zeta_{q'}},\label{eq:thetap}\\
    \cos\beta_1=&\frac{\cosh\eta_{p'}\cosh\eta_q-\cosh\zeta_{q'}}{\sinh\eta_{p'}\sinh\eta_q},\label{eq:beta1}\\
    \cos\beta_3=&\frac{\cosh\eta_p\cosh\eta_{q'}-\cosh\zeta_q}{\sinh\eta_p\sinh\eta_{q'}},\label{eq:beta3}\\
    \cos\beta_{21}=&\frac{\cosh\eta_2\cosh\eta_{p'}-\cosh\zeta_{q'}}{\sinh\eta_2\sinh\eta_{p'}},\label{eq:beta21}\\
    \cos\beta_{23}=&\frac{\cosh\eta_2\cosh\eta_p-\cosh\zeta_q}{\sinh\eta_2\sinh\eta_p},\label{eq:beta23}
\end{align}
where $\eta_2$ is the rapidity associated with the momentum of particle $2$ and is defined by
\begin{align}
    \cosh\eta_2={}&\cosh\zeta_{q'}\cosh\eta_{p'}\notag\\
    &-\sinh\zeta_{q'}\sinh\eta_{p'}\cos\theta',
    \label{eq:eta2}
\end{align}
and $\sinh\eta_2=\sqrt{\cosh^2\eta_2-1}$.

We have checked that the relativistic formulation reproduces the nonrelativistic result in the corresponding limit. The momentum grids and treatment of propagator and two-body-amplitude singularities follow Ref.~\cite{Zhai:2025grs}, which benchmarks the wave-packet method against standard Faddeev results for $A_y$ and demonstrates its numerical convergence. The integrals in Eq.~\eqref{eq:P-matrix-element-final} are evaluated using 8-point Gaussian quadrature. Projection of Eq.~\eqref{eq:breakup-equation} onto the three-body wave-packet basis yields a linear system, which is solved with GMRES~\cite{doi:10.1137/S1064827599364659} using the partial-wave truncation specified in the main text. 

\par\medskip\noindent\begin{minipage}{\columnwidth}
    \makeatletter\def\@captype{figure}\makeatother
    \centering
    \includegraphics[width=8.0cm]{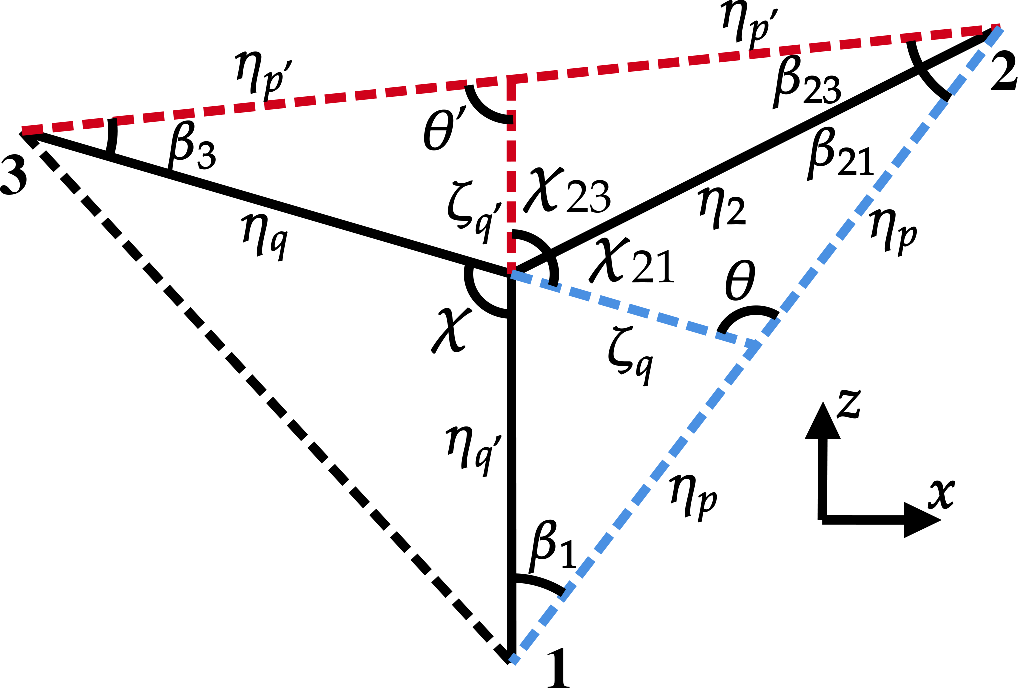}
    \caption{Relativistic kinematic configuration used to evaluate the permutation-operator matrix elements, with momentum assignments following Ref.~\cite{Zhai:2025grs}. The boost parameters and angular variables are defined in the text.}
    \label{configuration}
\end{minipage}\par\medskip

\section*{$S$ matrix and observables}

We determine the normalization of the elastic $nd$ $S$ matrix from the deuteron-pole contribution to the elastic cut, evaluated below the three-nucleon breakup threshold. Combining Eqs.~\eqref{eq:breakup-equation} and~\eqref{eq:elastic-scattering-equation}, we obtain
\begin{align}
    U=PG^{-1}+PG^{-1}(GtG)U.\notag
\end{align}
Since $(PG^{-1})^{-1}$ has no absorptive part below the three-nucleon breakup threshold, we have
\begin{align}
    U^{-1}=(PG^{-1})^{-1}-GtG\Longrightarrow\operatorname{Im}U^{-1}=-\operatorname{Im}GtG.\notag
\end{align}
The absorptive contribution is determined by the deuteron-pole part of the two-nucleon amplitude, 
\begin{align}
    t_{\mathrm{pole}}=\frac{|\Gamma\rangle\l\Gamma|}{\sqrt{s}-E_q-\sqrt{m_d^2+q^2}+i\epsilon}.\notag
\end{align}
The contribution of the deuteron pole to the elastic $nd$ cut therefore yields
\begin{align}
    \operatorname{Im}U^{-1}=\frac{1}{8\pi^2}\frac{E_q\sqrt{m_d^2+q^2}}{\sqrt{s}}q\ |\psi\rangle\l\psi|,
    \label{eq:unitarity}
\end{align}
where $q$ is the on-shell $nd$ relative momentum. 

The elastic-cut coefficient fixes the relation between the scattering amplitude and the $S$ matrix in the elastic partial-wave space:
\begin{align}
    S=1-\frac{i}{4\pi^2}\frac{E_q\sqrt{m_d^2+q^2}}{\sqrt{s}}q\ \l\psi|U|\psi\rangle, 
    \label{eq:S-matrix}
\end{align}
where $1$ denotes the identity matrix. This normalization also ensures elastic unitarity below the breakup threshold.

With this $S$-matrix normalization, the spin-scattering matrix has the partial-wave expansion
\begin{align}
    &\mathcal{M}_{m_dm_n,m_d'm_n'}(\theta)\notag\\
    =&\frac{2\pi i}{q}\sum_{\substack{J,\lambda,\Sigma \\ \lambda',\Sigma'}}\sum_{\substack{m_\Sigma,m_{\Sigma'} \\ m_\lambda,M}}\l\lambda m_\lambda\Sigma m_\Sigma|JM\rangle\left\l 1m_d\frac{1}{2}m_n\middle|\Sigma m_\Sigma\right\rangle\notag\\
    &\times \l\lambda'0\Sigma'm_{\Sigma'}|JM\rangle\left\l 1m_d'\frac{1}{2}m_n'\middle|\Sigma'm_{\Sigma'}\right\rangle\notag\\
    &\times \sqrt{\frac{2\lambda'+1}{4\pi}}Y_{\lambda m_\lambda}(\theta,0)\left(S_{\lambda\Sigma,\lambda'\Sigma'}^{J^P}-\delta_{\lambda\lambda'}\delta_{\Sigma\Sigma'}\right),\label{eq:spin-scattering-matrix}
\end{align}
Here, $m_d$ and $m_n$ label the deuteron and neutron spin projections, respectively. The differential cross section and neutron analyzing power follow from Eqs.~\eqref{eq:cross-section-main} and~\eqref{eq:power-analysis} of the main text.

\section*{Elastic $nd$ scattering at higher energies}

\begin{figure*}[t]
    \centering
    \includegraphics[width=14.0cm]{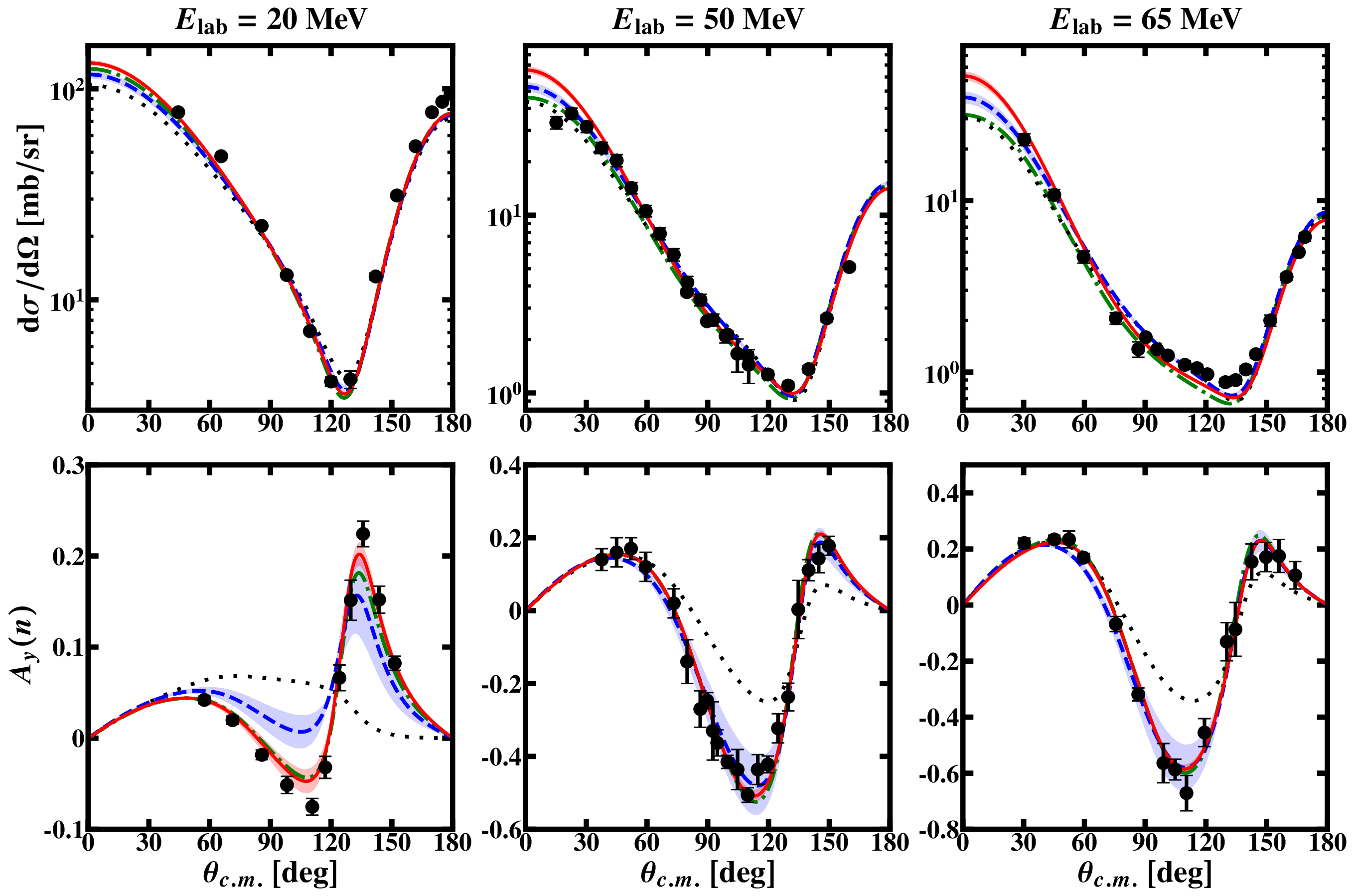}
    \caption{Differential cross sections (upper panels) and neutron
    analyzing powers $A_y(n)$ (lower panels) for elastic $nd$ scattering.
    The calculations are shown at $E_{\mathrm{lab}}=20$, $50$, and
    $65~\mathrm{MeV}$, from left to right. The curves and bands follow
    the conventions of Fig.~\ref{fig:nd-low-energy} of the main text.
    Black circles denote the experimental data taken from
    EXFOR~\cite{Otuka:2014wzu} and Ref.~\cite{Shimizu:1982lqa}.}
    \label{fig:nd-higher-energy}
\end{figure*}

\section*{Spin-orbit dynamics and the neutron analyzing power}

\begin{samepage}
In a simple model of the $nd$ interaction, the incident neutron interacts once with either constituent of a $^3S_1$ deuteron. Since low-energy $A_y$ is particularly sensitive to the $NN$ $^3P_j$ waves, we focus on an interacting pair with $L=S=1$. For the component in which the spectator is in a relative $S$ wave, changing the coupling order from $[L(S\,\tfrac12)\tfrac32]J$ to $[(LS)j\,\tfrac12]J$ gives
\begin{equation}
    \widetilde V_J=4\sum_{j=0}^{2}(2j+1)
    \begin{Bmatrix}
        1 & 1 & j \\
        \tfrac12 & J & \tfrac32
    \end{Bmatrix}^{\!2} V_j,
    \label{eq:triplet-quartet-kernel}
\end{equation}
\end{samepage}
where $V_j=V_{^3P_j}$ and $\widetilde V_J$ is the matrix element of the effective $nd$ interaction in the $^4P_J$ wave. Taking the same linear combination as for the three $^4P_J$ amplitudes gives
\begin{align}
    &-5\widetilde V_{1/2}-4\widetilde V_{3/2}+9\widetilde V_{5/2}=-\frac53\mathcal V_{LS}.
    \label{eq:triplet-quartet-combination}
\end{align}
This identifies $\mathcal V_{LS}$ in Eq.~\eqref{eq:triplet-P-spin-orbit} as the combination of two-nucleon potentials probed by $A_y$ in this model. 

\begin{figure}[tb]
    \centering
    \includegraphics[width=0.9\columnwidth]{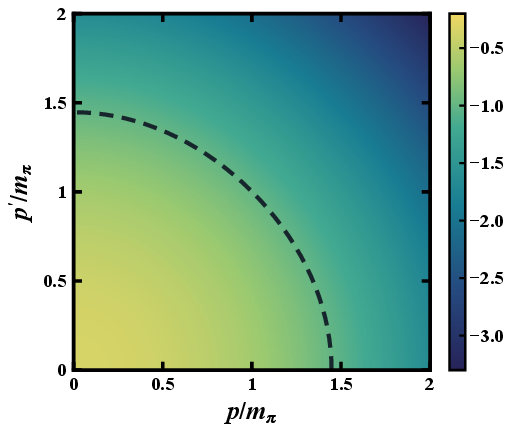}
    \caption{Ratio of the $1/m^2$ and $1/m$ contributions to the triplet-$P$ spin-orbit strength from subleading TPE. The color shows this ratio as a function of the incoming and outgoing $NN$ relative momenta $p$ and $p'$. Along the dashed curve, the two contributions are equal in magnitude and opposite in sign. }
    \label{fig:ci-LS-projection}
\end{figure}

We expand the two-pion-cut part of subleading TPE in $1/m$ and express each order in Pauli spin operators. In the triplet-$P$ combination above, the spin-scalar and rank-two tensor terms cancel by angular-momentum orthogonality. The surviving spin-orbit operator is $i(\boldsymbol\sigma_1+\boldsymbol\sigma_2)\cdot(\boldsymbol p'\times\boldsymbol p)$. The first two contributions to its coefficient are the $1/m$ term of Ref.~\cite{Kaiser:2001pc} and the $1/m^2$ correction,
\begin{align}
    F_{LS}^{(1)}(k)={}&\frac{L(k)}{96\pi^2mf_\pi^4}\Bigl\{-6c_2g_A^2w^2\notag\\*
    &+c_4(\bm\tau_1\cdot\bm\tau_2)
    \bigl[g_A^2(8m_\pi^2+5k^2)+w^2\bigr]\Bigr\},\label{eq:ci-so-1m}\\
    F_{LS}^{(2)}(k)={}&\frac{g_A^2A(k)}{128\pi m^2f_\pi^4}\Bigl\{6(2m_\pi^2+k^2)\notag\\*
    &\quad\times\bigl[4c_1m_\pi^2-c_3(2m_\pi^2+k^2)+c_2w^2\bigr]\notag\\*
    &-c_4(\bm\tau_1\cdot\bm\tau_2)(3k^4+12m_\pi^2k^2+16m_\pi^4)\Bigr\}.\label{eq:ci-so-2m}
\end{align}
Projection onto the triplet $P$ waves, where $T=1$ and $\langle\bm\tau_1\cdot\bm\tau_2\rangle=1$, gives
\begin{equation}
    \frac{\mathcal V_{LS}^{(2)}}{\mathcal V_{LS}^{(1)}}
    =\frac{\int_{-1}^{1}dz\,(1-z^2)\langle F_{LS}^{(2)}(k)\rangle_{T=1}}
    {\int_{-1}^{1}dz\,(1-z^2)\langle F_{LS}^{(1)}(k)\rangle_{T=1}},
    \label{eq:ci-so-order-ratio}
\end{equation}
where $k^2=p^2+p'^2-2pp'z$. Evaluating this expression with the relativistic $c_i$ values of Ref.~\cite{Lu:2021gsb} gives the momentum dependence shown in Fig.~\ref{fig:ci-LS-projection}. The ratio approaches approximately $-0.35$ at low momenta, reaches $-1$ at $p=p'\simeq m_\pi$, and exceeds unity in magnitude over a broad region with both momenta well below $\Lambda_b$. 

We also give the full nonpolynomial $1/m^2$ interaction below, using $\bm K=(\bm p'+\bm p)/2$ and omitting the common factor $g_A^2/(256\pi m^2f_\pi^4)$.
\par
\onecolumngrid
\begin{equation}
    \begin{aligned}
        V_{c_i}^{(2)}={}&V_C+(\bm\tau_1\cdot\bm\tau_2)W_C+(\bm\tau_1\cdot\bm\tau_2)\left[W_S\,\bm\sigma_1\cdot\bm\sigma_2+W_T(\bm\sigma_1\cdot\bm k)(\bm\sigma_2\cdot\bm k)\right]\\
        &+i(V_{LS}+(\bm\tau_1\cdot\bm\tau_2)W_{LS})(\bm\sigma_1+\bm\sigma_2)\cdot(\bm k\times\bm K)\\
        &+(\bm\tau_1\cdot\bm\tau_2)\Bigl[W_K(\bm\sigma_1\cdot\bm K)(\bm\sigma_2\cdot\bm K)
        +W_{\Sigma L}\bigl[\bm\sigma_1\cdot(\bm k\times\bm K)\bigr]\bigl[\bm\sigma_2\cdot(\bm k\times\bm K)\bigr]\Bigr].
    \end{aligned}
    \label{eq:ci-sum-2m-operators}
\end{equation}

\begin{subequations}
    \label{eq:ci-2m-coefficients}
    \begin{align}
        &V_C=6A(k)\Bigl\{-c_3k^6+4\bigl[(c_1+c_2-c_3)m_\pi^2-2c_2K^2\bigr]k^4+4\bigl[(2c_1+3c_2-c_3)m_\pi^4-12c_2m_\pi^2K^2+c_2(\bm k\cdot\bm K)^2\bigr]k^2\label{eq:ci-2m-VC}\\*
        &{}+8c_2m_\pi^4(m_\pi^2-8K^2)+8(5c_2-c_3)m_\pi^2(\bm k\cdot\bm K)^2\Bigr\}+\frac{24(2c_1+4c_2-c_3)m_\pi^3(\bm k\cdot\bm K)^2}{k^2}\bigl[4m_\pi A(k)-1\bigr]+\frac{24(2c_1+c_3)m_\pi^7}{w^2},\notag\\*
        &W_C=4 c_4k^2(2m_\pi^2+k^2)^2A(k),\label{eq:ci-2m-WC}\\*
        &V_{LS}=12(2m_\pi^2+k^2)\bigl[4c_1m_\pi^2-c_3(2m_\pi^2+k^2)+c_2w^2\bigr]A(k),\label{eq:ci-2m-VSO}\\*
        &W_{LS}=-2c_4(3k^4+12m_\pi^2k^2+16m_\pi^4)A(k),\label{eq:ci-2m-WSO}\\*
        &W_T=c_4\bigl(3k^4+12m_\pi^2k^2+8m_\pi^4-4K^2w^2\bigr)A(k)+\frac{4c_4(\bm k\cdot\bm K)^2}{k^2}\bigl[w^2A(k)-m_\pi \bigr],\label{eq:ci-2m-WT}\\*
        &W_S=-c_4k^2\bigl(3k^4+12m_\pi^2k^2+8m_\pi^4-4K^2w^2\bigr)A(k),\label{eq:ci-2m-WS}\\*
        &W_K=-4 c_4k^2w^2A(k),\label{eq:ci-2m-WK}\\*
        &W_{\Sigma L}=12 c_4w^2A(k).\label{eq:ci-2m-WSigmaL}
    \end{align}
\end{subequations}

\end{document}